\documentclass[twocolumn]{aa} 

\DeclareUnicodeCharacter{2212}{-}
\bibpunct{(}{)}{;}{a}{}{,} 

\usepackage{graphicx}
\usepackage{graphics}
\usepackage{txfonts}
\usepackage{xcolor}
\usepackage{listings}
\usepackage{natbib}
\usepackage{subcaption}
\usepackage{booktabs,caption}
\usepackage[flushleft]{threeparttable}
\usepackage{adjustbox}
\usepackage[]{hyperref}
\usepackage{float}
\usepackage{placeins}
\usepackage[switch]{lineno}
\usepackage{stfloats}

\begin{document} 

\defcitealias{2015ApJ...808...50M}{M15}
\defcitealias{2019MNRAS.490.4254N}{N19}

   \title{Variable stars in Local Group galaxies}
   \subtitle{VIII. A new look into the dSph galaxy Canes Venatici I}

   \author{P.J. Pérez-García\inst{1,2},
          M. Monelli\inst{3,1,2},
          M. Marengo\inst{4},
          C.E. Martínez-Vázquez\inst{5},
          P.B. Stetson\inst{6},
          M. Sánchez-Benavente\inst{2,1},
          C. Gallart\inst{2,1},
          G. Bono\inst{7,8,9},
          S. Cassisi\inst{3,10},
          G. Fiorentino\inst{8},
          M. Dall'Ora\inst{11},
          \and
          J.P. Mullen\inst{12,13}
}

    \institute{Departamento de Astrofísica, Universidad de La Laguna, E-38206 La Laguna, Tenerife, Spain
    \and
    IAC- Instituto de Astrofísica de Canarias, Calle Via Láctea s/n, E-38205 La Laguna, Tenerife, Spain
    \and
    INAF -- Osservatorio Astronomico di Abruzzo, via M. Maggini, sn, 64100 Teramo, Italy
    \and
    Florida State University, Department of Physics, 77 Chieftain Way, Tallahassee, FL 32306, USA
    \and
    NSF NOIRLab, 670 North A’ ohoku Place, Hilo, HI 96720, USA     
    \and
    Herzberg Astronomy and Astrophysics, National Research Council, 5071 West Saanich Road, Victoria, British Columbia V9E 2E7, Canada
    \and
    Department of Physics, Università di Roma Tor Vergata, Via della Ricerca Scientifica 1, 00133 Roma, Italy
    \and
    INAF -- Osservatorio Astronomico di Roma, via Frascati 33, 00040 Monte Porzio Catone, Italy
    \and
    INFN,  Sezione di Roma2, Università di Roma Tor Vergata, Via della Ricerca Scientifica, 1 , Roma, 00133, Italy
    \and
    INFN, Sezione di Pisa, Largo Pontecorvo 3, 56127 Pisa, Italy 
    \and
    INAF -- Osservatorio Astronomico di Capodimonte, Via Moiariello 16, 80131 Naples, Italy
    \and
    Department of Physics, University of North Florida, 1 UNF Dr., Jacksonville, FL 32224, USA
    \and
    Department of Physics and Astronomy, Vanderbilt University, VU Station 1807, Nashville, TN 37235, USA
        }

   \titlerunning{New variable stars in dSph CVnI}
   \authorrunning{Pérez-García et al.}

   \date{Received --, --; accepted --, --}

  \abstract
   {Canes Venatici I (CVnI) is a distant dwarf spheroidal galaxy (dSph) satellite of the Milky Way (MW). Recent estimates of its size and luminosity suggest that it does not belong to the ultra-faint class, but rather is similar to the classical MW dSph satellites.}
   {The aim of this work is to explore the variable stars of CVnI, as unambiguous tracers for reconstructing the evolutionary and chemical characteristics of potentially old and metal-poor systems.}
   {We analyse ground-based $BVI$ wide-field images of CVnI covering the main body of the galaxy, out to 3 times r$_h$. We provide a new distance estimate based on the reddening free period-Wesenheit relation of RR Lyrae stars (RRLs). In addition, the early chemical evolution of CVnI is studied using their iron distribution, obtained by employing inverse PL relations in the I band.}
   {We have found a total of 111 variable stars. 87 are new detections, of which 82 are RRLs, one is an anomalous Cepheid (AC), one is a field star, and three were initially identified as 'peculiar'. We derived a true distance modulus of \textit{${(m - M)_o}$} = 21.69 ${\pm}$ 0.05 mag (218 $\pm$ 7 kpc). We also derived a metallicity distribution of RRLs that is in substantial agreement with those derived spectroscopically from red giant branch stars (RGB) and photometrically by the star formation history (SFH). Furthermore, we analyse in detail the three newly found peculiar variable stars. We analysed various scenarios that might explain their true nature, but none of them proved sufficiently robust, so we ultimately left their classification as uncertain.}

   \keywords{Galaxy: distance -- Galaxy: chemical composition -- Galaxy: pulsating stars}

   \maketitle

\section{Introduction}\label{sec:Intro}

The Local Group (LG) is an excellent natural laboratory for studying the evolution of the Universe, and within it, the dwarf satellite galaxies of the Milky Way (MW) and M31 are particularly interesting for understanding the early Universe. The cold dark matter ($\Lambda$CDM) cosmological model posits a hierarchical formation of low-mass dark matter halos and their contribution to the formation of larger structures, such as the MW itself. Therefore, the study of the evolution of these low-mass halos -- the progenitors of dwarf galaxies -- and of their characteristics and physical properties should provide a highly valuable insight into what these large structures were like at the beginning of their evolution. For this reason, during this century, the search for and study of dwarf and ultra-faint galaxies in the LG has enjoyed renewed momentum. The extensive catalogues of these objects that are currently available provide very precise information on their distances, morphologies, dynamics, and chemical compositions \citep[e.g.][]{2012AJ....144....4M, 2018ApJ...860...66M, 2026ApJ..1000...87T}. However, what seemed to be positive for improving or consolidating our theories about the early Universe and how it came to be as it is today is paradoxically affecting the understanding of the cosmological context.

As is often the case in science, taxonomies are ‘living’ classifications, in the sense that they must evolve as new elements are identified for inclusion in them. They usually start with ‘easily’ separable typologies when there are few elements, and move on to much more complex classifications when the number of elements grows and present intermediate and overlapping characteristics between the originally established classes. In this sense, astrophysics and in our case the dwarf galaxies of the LG are no exception. The morphologies, sizes, shapes, luminosities, locations, and star formation histories (SFHs) of currently known galaxies show a diversity for which there is still no global explanation. Examples of this diversity include: i) the density-morphology relation hypothesis \citep{1999AJ....117.2211V,2010AdAst2010E..25M}, which postulates that old and metal-poor spheroidal dwarfs (dSph) are fundamentally located near the MW or M31.  
However, outliers to this relation, such as Cetus \citep{2010ApJ...720.1225M} and Tucana \citep{2010ApJ...722.1864M}, have been found in isolated environments, where the SFH would tend to be more prolonged \citep[see also Fast and Slow dwarfs classification in][]{2015ApJ...811L..18G}; ii) similarly, the existence of dwarf galaxies that have evolved in radically different ways despite having similar masses and possibly having spent much of their lives in isolated environments, such as Eridanus II \citep{2021ApJ...909..192G}, with extremely short star formation that stopped abruptly soon after their formation, compared to Leo T, which has maintained star formation until practically the present day \citep{2012ApJ...748...88W,2012ApJ...756..108C}; iii) the discovery of an increasing number of galaxies that can be located on the diffuse border between a dSph and an ultra-faint dwarf (UFD), such as Canes Venatici I (CVnI), which raises doubts about these boundaries between different morphological types \citep{2019ARA&A..57..375S}.

This leads to continued deepening in the study of these types of galaxies to obtain the most accurate picture possible of their histories and characteristics. The latest advances in colour-magnitude diagram (CMD) fitting techniques are yielding increasingly accurate and reliable results in the description of their SFHs, metallicity distribution functions (MDFs), and age-metallicity relationships (AMRs) \citep[e.g.][]{2024A&A...687A.168G}. However, these diagnostics can be complemented by others based on independent information, among which the analysis of pulsating variable stars stands out. The pulsation characteristics and average magnitudes of variable stars are intrinsically related to their age, mass, and metallicity, making them excellent tracers of their host populations. Among variable stars, RR Lyrae stars (RRLs) are widely regarded as some of the most reliable tracers of ancient ($>$10 Gyr) stellar populations. On the basis of theoretical and observational evidence \citep{2013osp..book.....C, 2015pust.book.....C}, RRLs are associated with the evolution of metal-poor, low-mass ($\sim$0.7-0.6M$_\odot$) stars
during their core He-burning phase, which places them on the horizontal branch (HB) and implies ages greater than 10 Gyr \citep{walker1989ccd,2020A&A...641A..96S}. In addition, RRLs provide precise distance estimates and, through their properties (metallicity, spatial distribution, pulsation characteristics), offer an independent way to analyse the earliest phases of evolution of their host systems. Furthermore, RRLs are easy to identify, given their position in the HB instability strip and their very characteristic light curves, whose average magnitudes place them within the reach of ground-based observatories in most dwarf galaxies satellites of the MW. All this makes them ideal candidates for complementary studies of the stellar populations of these galaxies, given that the RRLs we see now formed in the early stages of their host systems, offering a direct view of the conditions that existed during their earliest evolutionary stages.

This work focuses on variable stars in the MW satellite galaxy CVnI. Discovered by \citet{2006ApJ...643L.103Z}, they estimated a distance of $\sim$$220_{-16}^{+25}$ kpc and a half-light radius of $\sim$8.5 arcmin or $\sim$550 pc measured at that distance.
Initially, it was classified as an UFD, because it was discovered at the same time as other faint galaxies and because its parameters correspond to a faint object. This is partly due to its distance and large size, despite being one of the brightest galaxies in V magnitude. However, given that some of its parameters are similar to those of other galaxies considered classic dwarfs, such as Draco and Ursa Minor, it is unclear whether it can be strictly classified as a UFD, but rather on the diffuse border between this type and classic dSPhs. Determining whether its oldest stellar populations and early chemical evolution resemble those of classical dSphs or those of genuine UFDs may provide valuable constraints on the mechanisms that regulated star formation and chemical enrichment in low-mass dark matter halos during the earliest evolutionary stages of the Universe.

CvnI has been studied in several previous works, which generally agree that it has a predominantly old ($>$ 10 Gyr) and low-metallicity stellar population, with [Fe/H] $<$ $-$1.8 dex on average \citep{2006MNRAS.373L..70I,2007ApJ...670..313S,2008AJ....135.1361D,2008ApJ...674L..81K,2008ApJ...685L..43K,2011ApJ...727...78K,2011ApJ...727...79K,2008ApJ...672L..13M,2010MNRAS.402.1357U,2012ApJ...744...96O,2012AJ....144....4M,2013ApJ...767..134V,2014ApJ...789..147W,2014ApJ...789..148W,2018ApJ...860...66M,2020ApJS..247....7H,2023ApJS..268...19W}. However, there are discrepancies between works about the possible existence of younger and more metal-rich subpopulations. \citet{2006MNRAS.373L..70I}, based on a spectroscopic study, found the existence of a group of stars that they identified as a cold kinematic component potentially related to a population of young stars with a metallicity range between ($-$1.9 $\leq$ [Fe/H] $\leq$ $-$1.5). \citet{2008ApJ...672L..13M}, defended the existence of a very young population of stars with ages of $\sim$ 1.4 – 2.0 Gyr and metallicity [Fe/H] $\sim$ $-$1.5. \citet{2012ApJ...744...96O} considered the existence of at least two populations with different metallicities. More recently, Pérez-García et al. (2026, accepted) found that the SFH of CVnI is dominated by an old episode of star formation, with a maximum duration of 1.8 Gyrs and with its peak at $\sim$11.8 Gyr (interestingly, well after the end of the reionisation epoch). This same work found that the metallicity [Z/H] of CVnI population rose quickly from -2.4 to -1.5 dex.

Regarding the CVnI variable stars, the only previous work dedicated to them is that of \citet{2008ApJ...674L..81K}, who identified 23 RRL stars and 3 anomalous Cepheids (ACs), from which they estimated \textit{${(m - M)_o}$}  = 21.62 ± 0.06 mag, and in turn a distance of d =  $210_{-5}^{+7}$  kpc. Their position in the period-amplitude diagram led them to suggest that CVnI is an Oosterhoff-intermediate object. 

In this work, we reanalyse and expand the catalogue of variable stars in CVnI, based on extensive existing ground-based photometry data. We also compare the properties of the stellar population of CVnI inferred from RRL stars with those derived from recent CMD-based studies of the galaxy. This paper is organised as follows: Sect. \ref{sec:data} presents the observational data used, the variable stars identification, and discusses the classification and properties of the detected variable stars; Sect. \ref{sec:Distance} describes the methods used for the calculation of the distance of the galaxy; Sect. \ref{sec:Metallicity} details the calculation of the photometric metallicity of stars, analyses the possible existence of spatial or metallicity gradients, and examines in detail a group of variable stars with an unclear classification. Finally, section 5 presents the conclusions and the final summary.

\section{Data. Variable stars identification and characterisation}\label{sec:data}

\subsection{Data and data reduction}

\begin{table*} 
\centering
\caption{Summary of the observation of CVnI\/.}
\label{tab_obs}
\begin{threeparttable}
\begin{tabular}{llllcccc}
 Run ID    &  Dates &  Telescope &  Camera/Detector &  $N_B$ &  $N_V$ & $N_I$ &  multiplicity \\
\hline
\ 1 soar0802 & 2008 02 12-18    & SOAR   & SOI          & 22 & 62 & -- & $\times \, $2 \\
\ 2 suba18   & 2008 04 03       & Subaru & SuprimeCam   & --  &  8 & 18 & $\times \, $10 \\
\ 3 int0805  & 2008 05 24-27    & INT    & WFC          & 13 &  7 & 3 & $\times \, $4 \\
\ 4 int1501  & 2015 01 30       & INT    & WFC          &  1 &  1 & -- & $\times \, $4 \\
\ 5 int1502  & 2015 02 25       & INT    & WFC          &  1 &  1 & -- & $\times \, $4 \\
\ 6 int1602  & 2016 02 08       & INT    & WFC          & -- & 18 & 18 & $\times \, $4 \\
\ 7 int1606  & 2016 06 14       & INT    & WFC          & -- & -- & 10 & $\times \, $4 \\
\ 8 int1608  & 2016 08 12-13    & INT    & WFC          & -- &  9 & 10 & $\times \, $4 \\
\ 9 int1702a & 2017 02 02       & INT    & WFC          & -- & -- & 9 & $\times \, $4 \\
10 int1708   & 2017 08 02       & INT    & WFC          & -- &  9 & 9 & $\times \, $4 \\
11 int2205   & 2022 05 06-07    & INT    & WFC          & -- & 24 & -- & $\times \, $4 \\
12 int2304   & 2023 04 12-17    & INT    & WFC          & 25 & 47 & 25 & $\times \, $4 \\
\hline
\end{tabular}
\tablefoot{
   1.  Observer Espinoza;
   2.  Proposal ID o08108, observers Okamoto, Yamada and Onodera;
   3.  Proposal P15, observer Scowcroft;
   4.  Proposals "CAT S" and N22W, observers Oscoz and Vats;
   5.  Proposal C115, observer C. Martinez;
   6.  Proposal had, observer Alireza Molaeinez;
   7.  Proposal INO1, observer Javadi;
   8.  Proposal INO1/P9, observer Javadi;
   9.  Proposal INO1/P9, observers Saremi and Elham;
  10.  Proposal INO1, observers Phil Short and Javadi;
  11.  Proposal "CAT S";
  12.  Proposal C95, observers Monelli, Tinaut-Ruano and Arjona-Gálvez. }
\end{threeparttable}
\end{table*}

\begin{table}
\centering
\caption{Time series in the B,V,I filters.}
    \label{tab:time_series_all}
    \begin{tabular}{ccccc}
    Star Id    & Filter &  MJD   &  mag    &  err    \\
    \hline
    V1 & $B$ & 54611.423100 & 22.174 & 0.038 \\ 
    V1 & $B$ & 54611.432900 & 22.262 & 0.035 \\ 
    V1 & $B$ & 54612.439800 & 22.868 & 0.060 \\ 
    V1 & $B$ & 54612.457800 & 22.919 & 0.065 \\ 
    V1 & $B$ & 54612.467500 & 22.895 & 0.055 \\ 
    V1 & $B$ & 54612.543000 & 21.826 & 0.035 \\ 
    V1 & $B$ & 54612.545700 & 22.090 & 0.157 \\ 
    V1 & $B$ & 54612.547400 & 21.902 & 0.117 \\
\hline
\end{tabular}
\tablefoot{The full table is available online.}
\end{table}

\begin{table*} 
\tiny
\caption[]{Properties of variable stars in CVnI.}
\label{tab_parameters_short}
\begin{tabular}{ccccccccccccccccll}
 ID    &
 R.A. (deg)&
 Dec. (deg)&
 Period &
 $<B>$ &
 $\Delta_B$ &
 $<V>$ &
 $\Delta_V$ &
 $<I>$ &
 $\Delta_I$ &
 [Fe/H] (1) &
 Type &
 Mode (2) &
 Flag (3) &
 New (4)\\
\hline
V1     &  201.87125  &  33.63411  &  0.59000  &  22.526  &  1.335  &  22.221  &  0.93   &  21.767  &  0.559  &  --1.32  &  RRL  &  FU   &  0  & 0\\
V2     &  201.95950  &  33.63394  &  0.56861  &  22.542  &  1.221  &  22.26   &  1.047  &  21.778  &  0.699  &  --1.4  &  RRL  &  FU   &  0  & 0\\
V3     &  202.16112  &  33.62463  &  0.60515  &  22.591  &  1.287  &  22.236  &  0.987  &  21.769  &  0.468  &  --1.21  &  RRL  &  FU   &  0  & 0\\
V4     &  202.05929  &  33.60805  &  0.61560  &  22.629  &  1.05   &  22.245  &  0.724  &  21.58   &  0.668  &  --2.25  &  RRL  &  FU   &  0  & 0\\
V5     &  202.11983  &  33.60147  &  0.60045  &  22.512  &  1.184  &  22.193  &  0.987  &  21.582  &  0.597  &  --2.34  &  RRL  &  FU   &  0  & 0\\
V6     &  201.90570 &  33.59875  &  0.61255  &  22.596  &  0.662  &  22.259  &  0.614  &  21.709  &  0.43   &  --1.52 &  RRL  &  FU   &  0  & 0\\
V7     &  202.03833  &  33.58572  &  0.60846  &  22.401  &  1.08   &  22.106  &  0.695  &  21.522  &  0.651  &  --2.64  &  RRL  &  FU   &  0  & 0\\
V8     &  201.99037  &  33.56202  &  0.63770  &  22.628  &  0.617  &  22.255  &  0.422  &  21.635  &  0.644  &  --1.79  &  RRL  &  FU   &  0  & 0\\
V9     &  201.94087  &  33.55261 &  0.61931  &  22.603  &  0.981  &  22.241  &  0.681  &  21.702  &  0.376  &  --1.51  &  RRL  &  FU   &  0  & 0\\
V10    &  201.96700  &  33.55236  &  0.61755  &  22.576  &  1.012  &  22.229  &  0.872  &  21.616  &  0.809  &  --2.03  &  RRL  &  FU   &  0  & 0\\
\hline
\end{tabular}
\tablefoot{(1) The [Fe/H] value indicated is the one calculated using the inverse $I$-band period--luminosity--metallicity (PLZ) relation (PLI), in its global form, from \citet{2015ApJ...808...50M}.\\ 
(2) Pulsation mode: FU stands for FUndamental and F.O. for First Overtone.\\
(3) Qualitative index for the quality of the light curve of each star: 0 = valid light curve; 1 = problematic light curve.\\
(4) 1 = New discovery; 0 = Star already known.}

\end{table*}

\begin{figure}
\raggedright
\includegraphics[width= \columnwidth]
{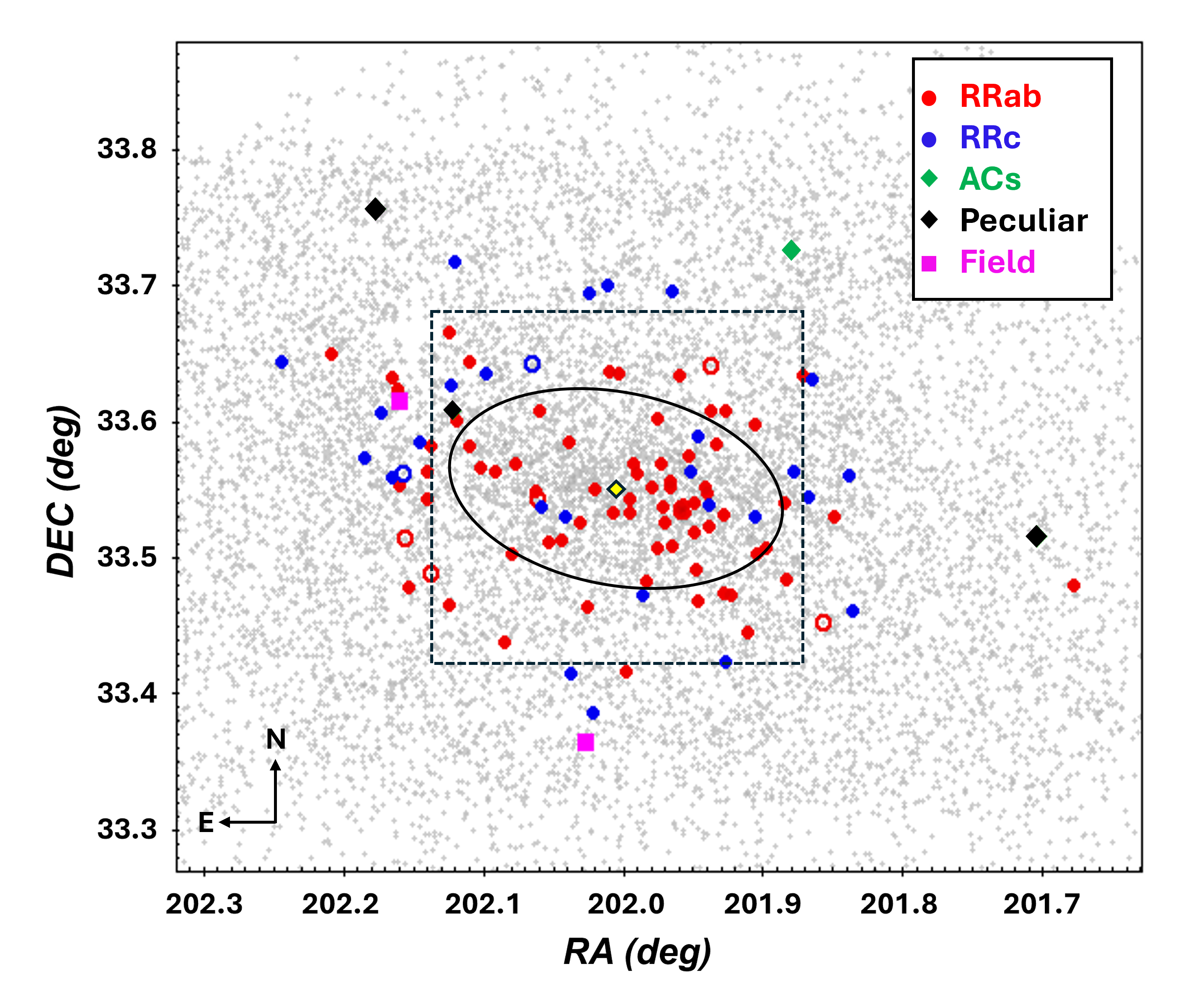}   
\caption{Spatial distribution of CVnI variable stars. Red and blue circles show the locations of RRab and RRc type stars, respectively. The AC star is shown as a green diamond. The black diamonds indicate the peculiar variables and the pink squares indicate the field variables. Empty symbols distinguish the stars with poor light curves. The ellipse has a 7.2 arcmin radius reaching the half-light radius, ${r_h}$, of CVnI, and was drawn using the centre (yellow diamond) from \citet{2012ApJ...744...96O}, and ellipticity and position angle (PA) from \citet{2018ApJ...860...66M}. The dashed square is the field of view (FOV) of the previous variable stars study by \citet{2008ApJ...674L..81K}. The background is the central section of a mosaic of 12475 CVnI stars from P.B. Stetson's homogeneous photometry collection.} 
\label{fig:position_variables} 
\end{figure}

\begin{figure}
\raggedright
\includegraphics[width= \columnwidth]
{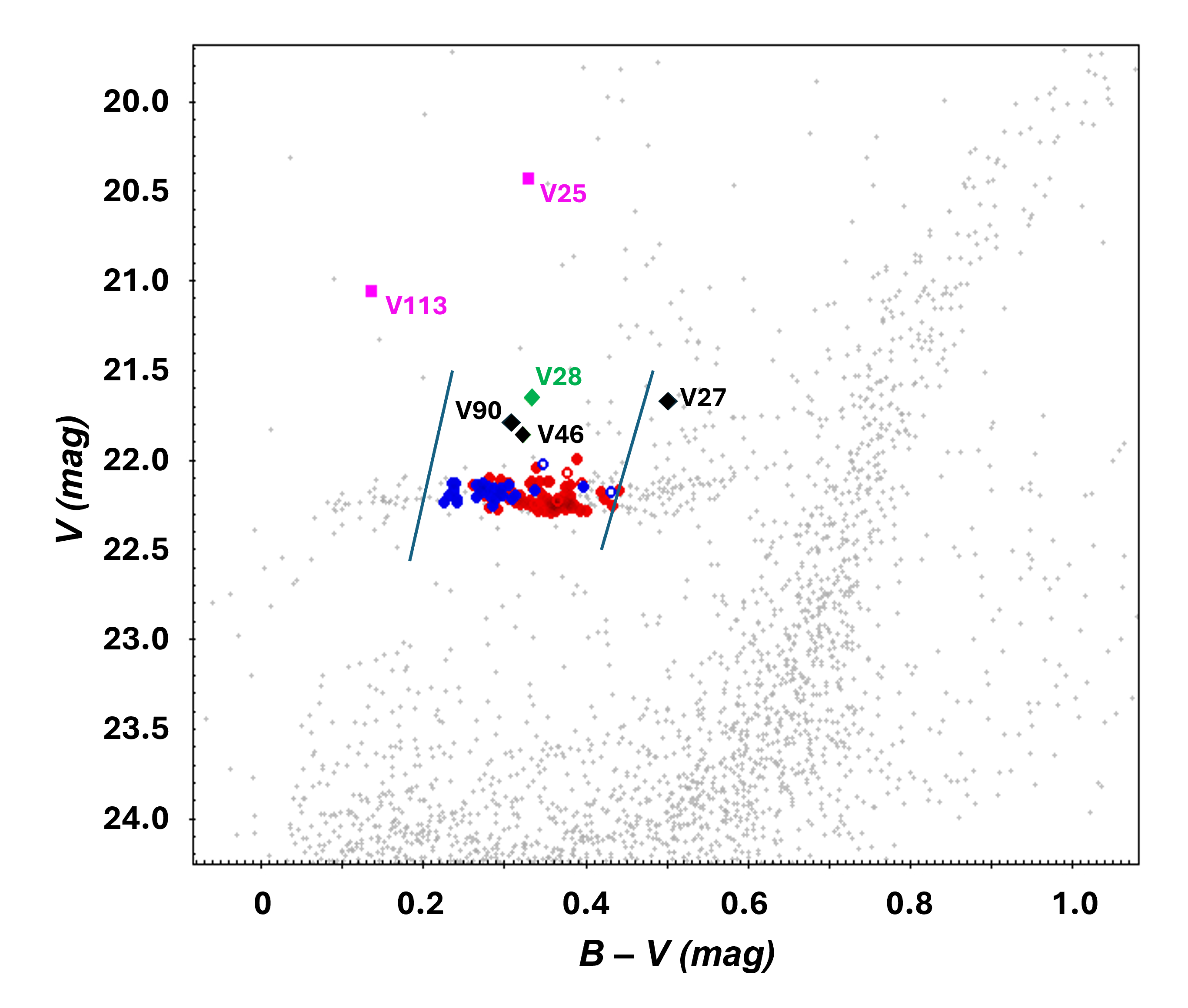}   
\caption{Location of CVnI confirmed variables on the \textit{(B--V, V)} CMD. Symbols and colours are the same as in Fig. \ref{fig:position_variables}, with empty symbols distinguishing stars with poor light curves.} 
\label{fig:CMD_Vars} 
\end{figure}

\begin{figure}
\raggedright
\includegraphics[width= \columnwidth]
{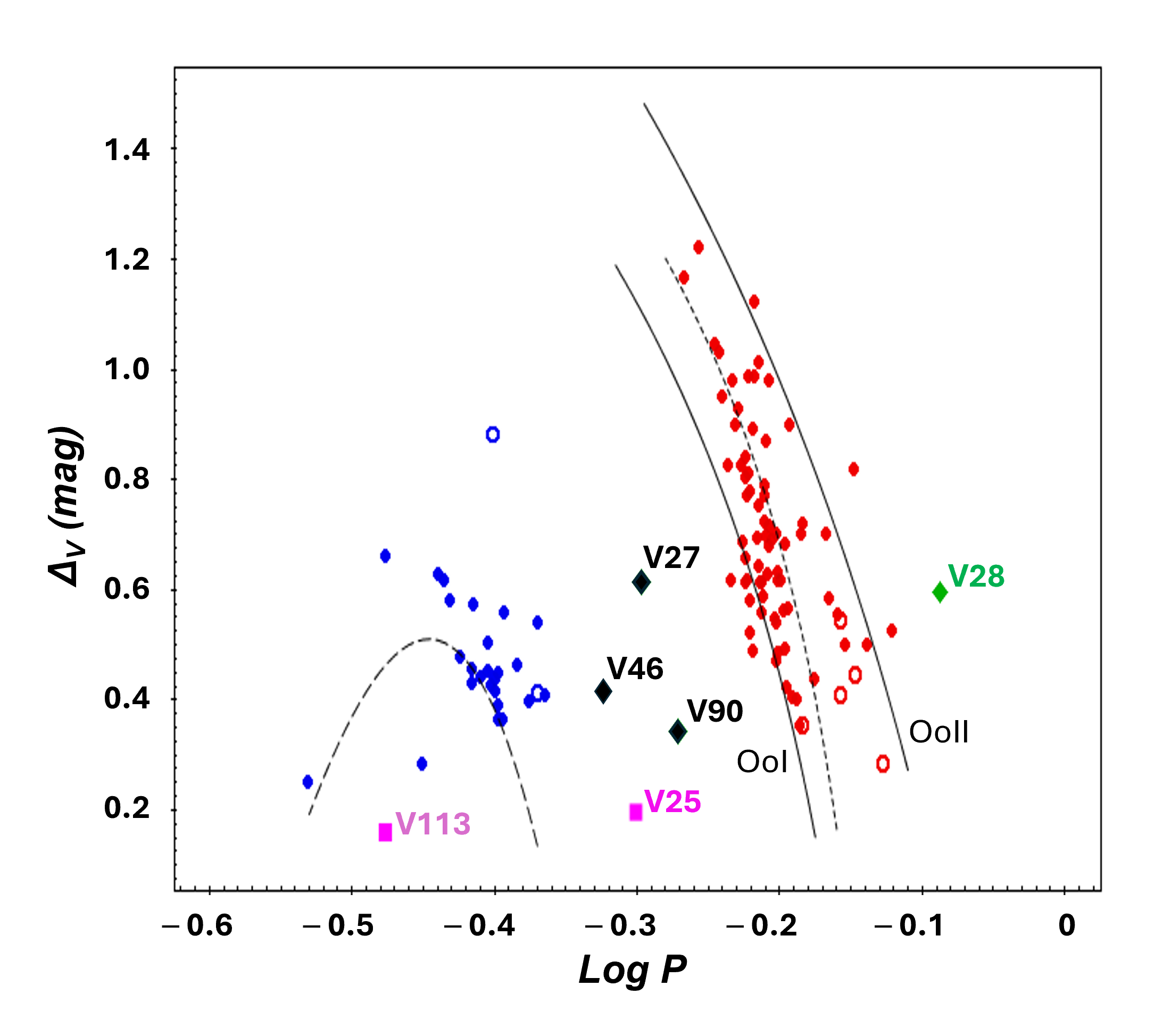}   
\caption{Period-amplitude (Bailey) diagram for all identified variables. Symbols and colours are the same as in Fig. \ref{fig:position_variables}, with empty symbols distinguishing stars with poor light curves. The solid and dotted lines display the analytical relations
for Oosterhoff type I (OoI) and type II (OoII) overdensities, and the Oosterhoff
intermediate loci, respectively, all derived in \citet{2019ApJ...882..169F}. The dashed curve was derived for RRc stars by \citet{2013AJ....146..119K}.} 
\label{fig:Diagrama_Bailey} 
\end{figure}

\begin{figure}
\raggedright
\includegraphics[width= \columnwidth]
{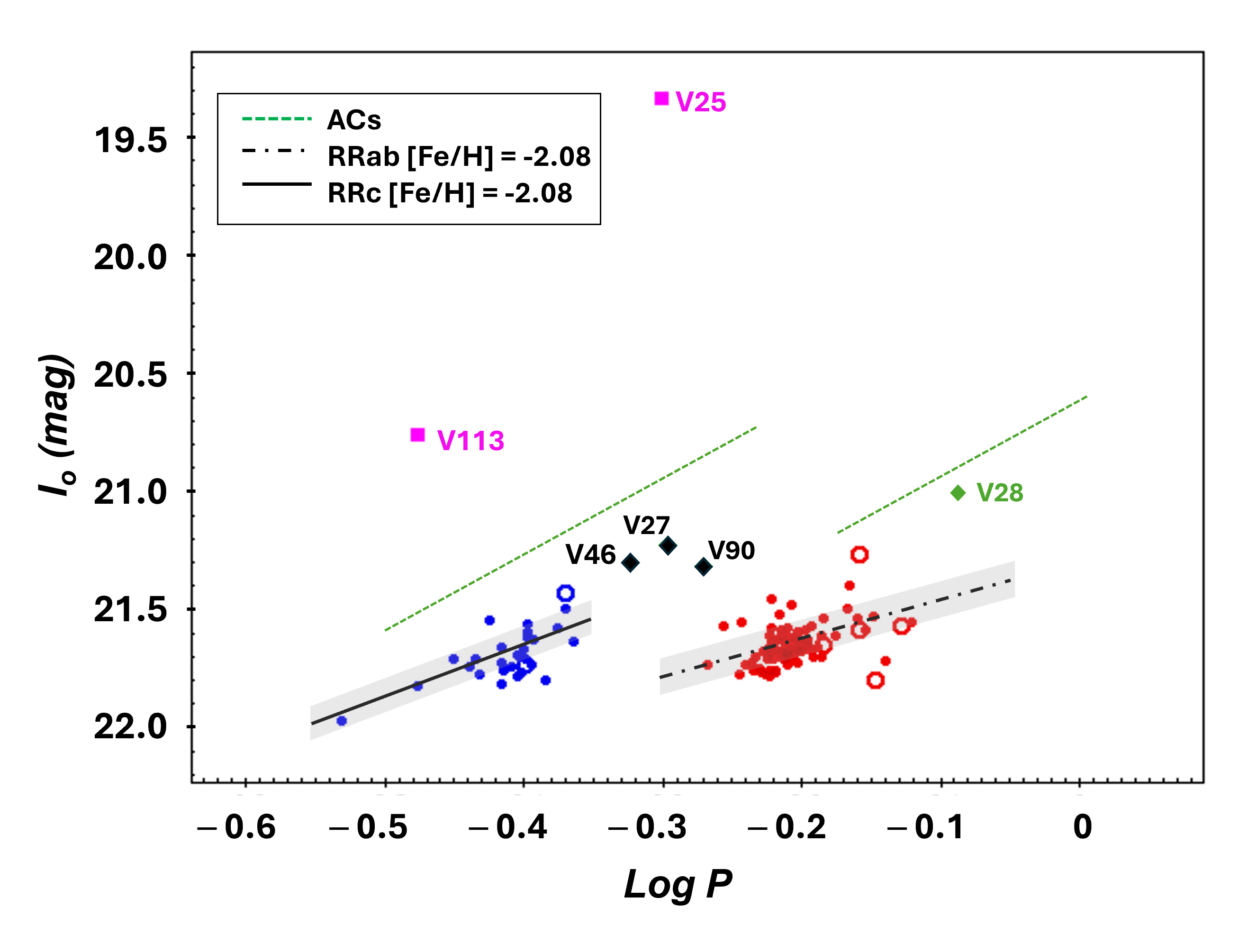}   
\caption{Period-luminosity (PL) diagram using \textit{${I_o}$} for all the identified variables. The point-dashed and solid black lines display the PLZ relations for RRL stars from \citetalias{2015ApJ...808...50M} and the green lines display the PLZ relations for ACs from \citet{2014MNRAS.437.2307R}. For all the relations we used [Fe/H] = $-$2.08 from \citet{2008ApJ...685L..43K}. The shaded zones mark the areas that lie between $\sigma_{[Fe/H]}$ = ${\pm}$0.46, \citep[also from][]{2008ApJ...685L..43K},}
\label{fig:PLIo} 
\end{figure}

\begin{figure*}[t]
\sidecaption
\includegraphics[width=12cm]{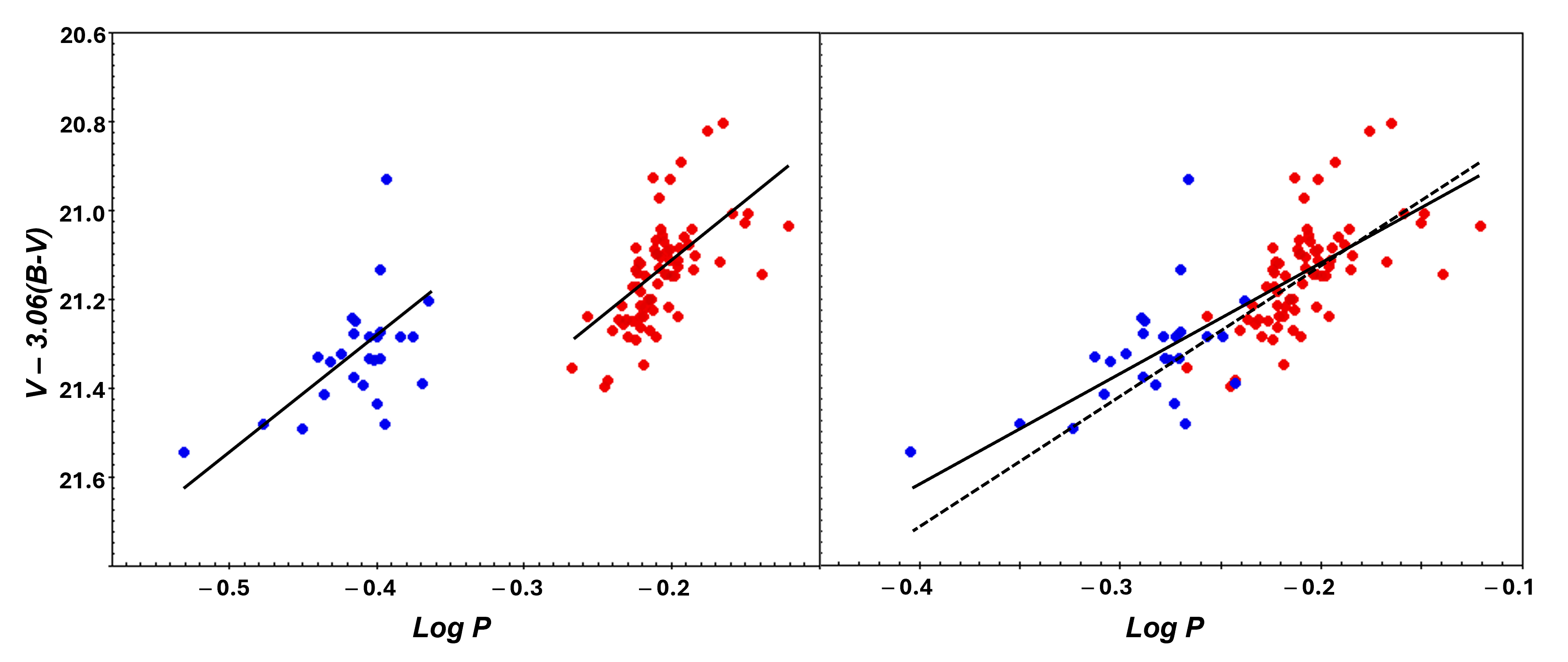}
\caption{Period--Wesenheit (PW) diagrams for the RRL stars with good light curves using the (B--V, V) band combination. Left panel: RRab and RRc shown separately, with \citetalias{2015ApJ...808...50M} PW fundamental and first overtone relations overimposed. Right panel: RRc fundamentalised, with \citetalias{2015ApJ...808...50M}, solid line, and \citet{2019MNRAS.490.4254N}, dotted line, period--Wesenheit--metallicity (PWZ) global relations overimposed.\smallskip
\smallskip
\smallskip
\smallskip
\smallskip
\smallskip
\smallskip
\smallskip
\smallskip
\smallskip
\smallskip
}
\label{fig:PWZ} 
\end{figure*}

We analysed ground-based photometry from the collection of homogeneous photometry by P. B. Stetson\footnote{https://www.canfar.net/storage/vault/list/STETSON/homogeneous/}. The data for CVnI consist of 1,388 individual CCD images observed over 26 nights and 12 observing runs covering 15 years. The photometric catalogue includes $BVI$ photometry for 12,475 sources covering a FOV of approximately 41.6x36.6 arcmin${^2}$ around the centre of the CVnI. 
Table \ref{tab_obs} reports the run names, observation dates, instrumentation (telescope/camera), number of images for filter passbands $BVI$, and multiplicity of each configuration. The median (maximum) number of phase points for the observed bands, $B$, $V$, and $I$, is 38 (47), 96 (120), and 32 (99), respectively.

Data reduction and calibration followed the procedures described in other papers of this series \citep[e.g.][]{2014PASP..126..616S,2016MNRAS.462.4349M}. DAOPHOT/ALLFRAME suite of routines \citep{1987PASP...99..191S,1994PASP..106..250S} was used to derive instrumental magnitudes, which were later calibrated on the Landolt photometric standard system \citep{2009AJ....137.4186L,2000PASP..112..925S}.

\subsection{Variable stars. Identification and classification}\label{sec:ident_and_class}

An initial list of candidate variable stars was identified using the procedures and tools developed by Peter B. Stetson, which have been widely used and validated for over 30 years \citep[see, e.g. ][]{2000PASP..112..925S, 2005PASP..117..563S, 1998PASP..110..533S, 2003PASP..115..413S,  2005PASP..117.1325S, 2014PASP..126..616S, 2019MNRAS.485.3042S}. A more detailed description of this method and its application to CVnI stars can be found in Appendix \ref{sec:Var_ident_proc}.

This procedure identifies 143 candidates, which were analysed using a sequential process: a first estimate of their periods was made using a string-length algorithm \citep{1996PASP..108..851S, 1998ApJ...508..491S}, and these period values were fed into an IDL program \citep{2009ApJ...699.1742B, 2016MNRAS.462.4349M, 2017ApJ...850..137M}, which allowed verification of the variability and fine-tuning of the periods. Additionally, average magnitudes and amplitudes of each star were estimated by fitting the light curves to templates in the $V$ band \citep{1999AJ....117.1313L}. This sequential procedure allowed us to obtain a definitive list of 111 confirmed variable stars, 87 of which are new discoveries (V27 to V113). The identifiers assigned to these new stars follow the nomenclature established by the first study of variables in the galaxy \citep{2008ApJ...674L..81K}, assigning ascending numbers according to decreasing declination. The rejected candidates were excluded because a reliable period could not be determined and/or because their light curves were clearly incomplete, the amplitude of their variations was minimal or negligible, or the variability shown was incompatible with RRL stars.

Table \ref{tab_parameters_short} provides a partial list\footnote{The full table is available online.} of variable stars, reporting ID, R.A., Dec., period, average magnitude and amplitude in the three mentioned bands. Column 11 lists the metallicity, calculated as explained in Sect. \ref{sec:Metal}, while columns 12 and 13 indicate the type of variable identified and the pulsation mode.  Column 14 include a qualitative index to classify the quality of the light curve of each star: flag = 0 means good light curve, while flag = 1 indicates a low-quality light curve (incomplete phase points, noisy, very low amplitude in the three bands,  etc.), estimated following the criteria used by, for example, \citet{2016MNRAS.462.4349M} and \citet{2025A&A...700A.201M}. The index is based on a visual inspection of the curves and has defined the list of good-quality variables used to calculate the distance of the galaxy in Sect. \ref{sec:Distance}. Finally, the last column indicates whether the star is a new discovery. The light curves for all stars are available in Appendices A and B, with a yellow background corresponding to those considered to be of good quality. Table \ref{tab:time_series_all} shows the time series photometry for all variable stars.

The variable stars were initially classified on the basis of their period, the shape of their light curves, and their position in the CMD diagram. Subsequently, their location in the period-luminosity (PL), period-amplitude (Bailey), and period-magnitude Wesenheit (PW) diagrams was used to establish the definitive classification (see Sect. \ref{sec:descript_and_char}). The definitive inventory includes 105 RRL stars (82 new discoveries), 1 new AC, 3 new 'peculiar' HB stars (V27, V46, V90), and 2 field variables (V25 and V113, the latter being a new discovery). Among RRL stars, 77 are fundamental pulsators (RRab, 59 new) and 28 are first overtones (RRc, 23 new).  It is worth noting that, with the current data, we have not identified any RRd-type variables. The only confirmed AC is V28, a newly discovered fundamental pulsator. V24, V25, and V26, previously identified as ACs by \citet{2008ApJ...674L..81K}, were reclassified as described in Sect. \ref{sec:descript_and_char} (see also appendix  \ref{sec:Comp_previous}).

The spatial distribution of the confirmed variables (Figure \ref{fig:position_variables}) shows that RRab stars are located mainly in the innermost part of the galaxy (within the half-light radius), showing a slightly asymmetrical distribution, with an apparent over-density to the west of the galaxy's centre. RRc stars are mainly located in the outer regions of the galaxy (mostly outside the half-light radius). A similar trend has been found in other dwarf galaxies such as Eridanus II \citep{2021MNRAS.508.1064M}. This empirical evidence is supported by the fact that RRc variables are associated with more metal-poor stellar populations when compared with RRab variables \citep{2021ApJ...908...20C, 2021ApJ...919..118F}. On the other hand, the confirmed AC and the three peculiar stars are all located outside the ${r_h}$.

\subsection{Variable stars. CMD, PL, Bailey analysis}\label{sec:descript_and_char}

Figure \ref{fig:CMD_Vars} shows the position of the variables in the (B--V V) CMD. The RRab (in red) and RRc (in blue) are located as expected, both globally and in relative position between the two types, within the limits usually established for the HB instability strip. The AC V28 (in green) is $\sim$ 0.4 magnitudes brighter than the HB. The three peculiar variables (in black) are also brighter than the HB: two of them, V46 and V90, $\sim$0.3 mag brighter, and V27 $\sim$0.4 mag brighter. The latter is located beyond, although very close to, the red edge of the instability strip. The position in the CMD of V113 (in magenta), brighter and bluer than any of the other confirmed variables, could be compatible with a young star with a mass greater than 2 solar masses. However, its location clearly outside the instability strip has raised doubts about its nature as a variable belonging to the galaxy. These doubts, reinforced by its distance from the galaxy centre, have led us to the working hypothesis that it is a field star. In the case of V25 (in magenta), although it lies within the instability strip, is significantly brighter than HB ($\sim$2 mag) and than V113. Given that it is also situated far from the centre of the galaxy, we have likewise classified it as a potential field star.

The Bailey diagram is shown in Figure \ref{fig:Diagrama_Bailey}. Superimposed on the Oosterhoff I and II lines for globular clusters \citep{2019ApJ...882..169F}, it can be seen that RRab stars appear to follow a steeper slope towards longer periods, similar to what was found for Cetus \citep{2012MNRAS.422...89M}, And III \citep{2017ApJ...850..137M} or Leo II \citep{2025A&A...700A.201M}, and in agreement with the suggestion made by \citet{2008ApJ...674L..81K} that CVnI is an Oosterhoff-intermediate type object. Note that V25, V27, V46, V90, and V113 are clearly outliers with respect to the theoretical curves.

Figure \ref{fig:PLIo} shows the PL diagram of all detected variable stars. The solid and point-dashed black lines display the PLZ relations\footnote{For all the theoretical relations in Figure \ref{fig:PLIo} we assumed a distance of ${(m - M)_0}$ = 21.69, from \citet{2008ApJ...685L..43K}} for RRLs from \citep[hereafter \citetalias{2015ApJ...808...50M}]{2015ApJ...808...50M}. We assume [Fe/H] = $-$2.08, as obtained by \citet{2008ApJ...685L..43K}, while the shaded zones show the metallicity dispersion $\sigma_{[Fe/H]}$ = ${\pm}$0.46. For AC stars, we displayed the PLZ relations (dashed green lines) from \citet{2014MNRAS.437.2307R}. It can be seen that the RRL stars follow the relations well and are consistent with the expected [Fe/H] range. In this diagram, the three peculiar stars stand in between the expected location of RRL stars and ACs, whilst V25 and V113 do not fit any of the theoretical curves. 

The loci in the CMD diagram for the three peculiar stars would have allowed them to be classified as ACs (despite the small difference in magnitude between the peculiars and the HB). However, their location in the PL and Bailey diagrams has led us to rule out that possible classification, suggesting that their classification is peculiar. Similarly, the high luminosity of both V25 and V113, and their location in the Bailey and PL diagrams, reinforces the doubts about their association with CVnI, and thus reinforces their classification as field stars. Finally, V24 and V26 did not show convincing variability in our analysis, and were discarded as variable stars.

\section{Distance to CVnI} \label{sec:Distance}

In this section we estimate the distance to CVnI, taking advantage of the well-established properties of both RRL stars and ACs as standard candles. The use of metal-dependent PLZ relations and PWZ relations has gained popularity in recent years \citep{2018MNRAS.479.4279M,2015MNRAS.454.1509M,2017ApJ...850..137M,2021MNRAS.508.1064M}, and a significant observational effort has been devoted to improve their calibration. Analogous relationships have been investigated more recently for AC stars as well \citep{2014MNRAS.437.2307R, 2017A&A...604A..29G, 2024A&A...683A.234B, 2025A&A...699A.370S}, thanks to the availability of data for a large number of them in the Magellanic Clouds, observed by the OGLE survey \citep{2008AcA....58..293S}. Additionally, significant improvements have been made thanks to the possibility of calibrating the relation to geometric distances derived thanks to the precise Gaia satellite parallaxes \citep[][]{2023A&A...674A..18C, 2023A&A...674A..17R, 2024A&A...689A.138N, 2024IAUS..376...84D, sanchez26}
 
However, one of the main challenges encountered when working with these relations is their dependence on the metallicity of the stars, given the scarcity of high-resolution spectroscopic estimates of metallicity in variable stars, particularly in distant galaxies. In the specific case of the CVnI galaxy, given also the large dispersion in the spectroscopic metallicity distribution of RGB stars, we decided to use the PW(B--V, V) relation, as it presents the smallest, almost negligible, dependency of metallicity (see, e.g. \citetalias{2015ApJ...808...50M}), for a given reddening law. This prevents the distance estimate from being affected by the possible intrinsic metallicity dispersion within the RRL stars, an occurrence found in Tucana \citep{2008ApJ...678L..21B} or Sculptor \citep{2015MNRAS.454.1509M}. We performed the calculation only for stars with good light curves and we used three different relations, assuming a mean reddening correction of E(B--V)=0.014 mag \citep{2012AJ....144....4M} with the \citet{1989ApJ...345..245C} law. Table \ref{tab:distances} summarises the distance values obtained with the different methods used. First, we adopted the theoretical relations developed by \citetalias{2015ApJ...808...50M} separating fundamental (FU) and first-overtone (FO) stars. This approach provided a true modulus \textit{${(m - M)_0}$} = 21.70 ${\pm}$ 0.07 mag. We also used the global relation by \citetalias{2015ApJ...808...50M}, after fundamentalising the periods of RRc stars. The derived true distance modulus, \textit{${(m - M)_0}$} = 21.69 ${\pm}$ 0.10 mag, is in excellent agreement with the previous value. Finally, we tested the relationships developed by \citet[][hereafter \citetalias{2019MNRAS.490.4254N}]{2019MNRAS.490.4254N}, also in global mode, with which we obtained a true distance modulus of 21.67 ${\pm}$ 0.10 mag. Figure \ref{fig:PWZ} shows the PW(B--V, V) relations obtained with the three methods. Taking the weighted average of the three results, we obtained \textit{${(m - M)_o}$} = 21.69 ${\pm}$ 0.05 mag (218 $\pm$ 7 kpc).  

Previous photometric studies of CVnI had established its distance using different indicators. The discoverer of the galaxy, \citet{2006ApJ...643L.103Z}, estimated a true distance modulus of $\sim$ 21.75 ${\pm}$ 0.20 mag based on the I-band magnitude of the tip of the red giant branch (RGB). \citet{2008ApJ...674L..81K} estimated 21.67 ${\pm}$ 0.06 mag using the first 25 RRL discovered. \citet{2008AJ....135.1361D} estimated 21.5 ${\pm}$ 0.2 mag using isochrone superposition on the CMD. \citet{2008ApJ...685L..43K} and \citet{2012ApJ...744...96O} found 21.69 ${\pm}$ 0.1 mag and 21.68 ${\pm}$ 0.08 mag, respectively, using the $V$-band magnitude of HB stars. Our \textit{${(m - M)_o}$} = 21.69 ${\pm}$ 0.05 mag distance obtained with the period-Wesenheit relation for RRLs is in excellent agreement with these previous values in the literature, and so we adopted it as the final true distance modulus.

Once we obtained distance estimates independent of metallicity, we wanted to compare them with what would be found assuming a specific metallicity value for RRL stars. To do this, we used the most comprehensive available spectroscopic study \citep{2008ApJ...685L..43K} and took the average value of [Fe/H] = -2.08 ${\pm}$ 0.02 established in it for RGB stars. Applying it to \citetalias{2015ApJ...808...50M} PLZ relations for RRL stars, we obtained a true distance modulus of 21.72 ${\pm}$ 0.09 mag, which is also in good agreement with the previous literature, indirectly supporting the quality of the periods and luminosities obtained for the RRLs. Note, however, that assuming a different metallicity would have had a mild impact on the distance determination, as this would vary by $\sim$ 0.02 mag for a change of 0.1 dex. A very recent study by \citet{2026ApJ...999..140G} has calculated new [Fe/H] values based on spectroscopy of calcium triplet (CaT) lines in CVnI RGB stars, systematically obtaining values lower than \citet{2008ApJ...685L..43K}, by approximately 0.2 dex. This change in the mean metallicity would shorten the distance by 0.03 mag.

\begin{table} 
\centering
\caption[]{Distances to CVnI.}
\label{tab:distances}
\begin{tabular}{llccc}
Relation       & $\textit{(m - M)}_{0}$ (mag)  &  D (kpc)\\
\hline
$W(B-V,V)$ FU-FO  [\citetalias{2015ApJ...808...50M}]      & 21.70 $\pm$ 0.07  & $219\pm9$ \\

$W(B-V,V)$ Global  [\citetalias{2015ApJ...808...50M}]       & 21.69 $\pm$ 0.10  & $218\pm11$ \\

$W(B-V,V)$ Global  [\citetalias{2019MNRAS.490.4254N}]  & 21.67 $\pm$ 0.05 & $216\pm12$ \\

$W(B-V,V)$ Mean   & 21.69 $\pm$ 0.05 & $219\pm12$ \\

\hline

$PLI$ Global   [\citetalias{2015ApJ...808...50M}]    & 21.72 $\pm$ 0.09  & $220\pm11$ \\
\hline
\end{tabular}

\end{table}

\section{Metallicity, gradients, and peculiar variables} \label{sec:Metallicity}

\subsection{Metallicity of the RRL stars} \label{sec:Metal}

\begin{figure}
\raggedright
\includegraphics[width= \columnwidth]
{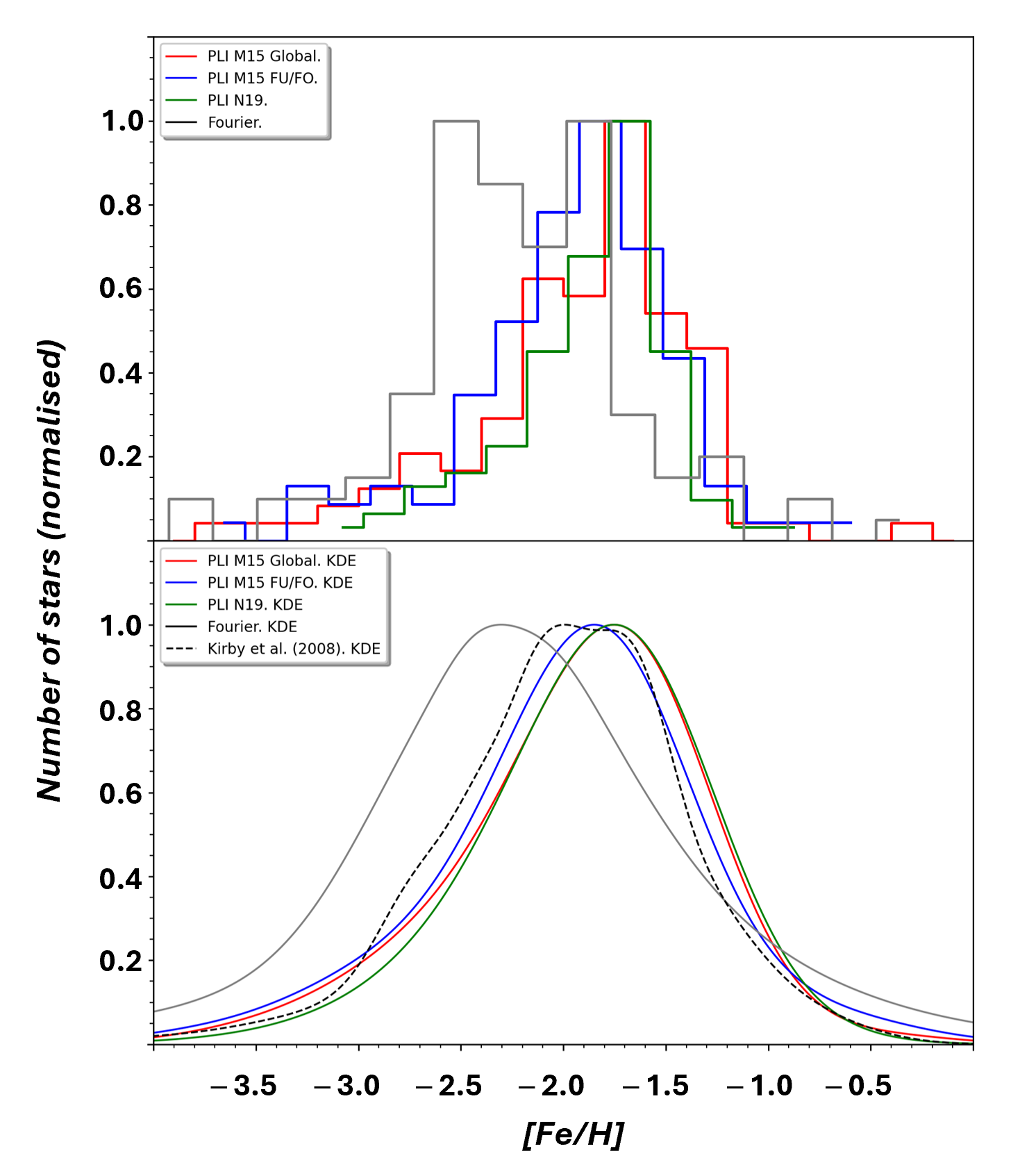}   
\caption{Top panel: Comparison of metallicity distributions of CVnI RRLs. Solid red line: Derived using \citetalias{2015ApJ...808...50M} PLI global relation. Solid blue line: Derived using \citetalias{2015ApJ...808...50M} PLI FU-FO relation. Solid green line: Derived using \citetalias{2019MNRAS.490.4254N} PLI relation. Solid grey line: Derived using period-Fourier-metallicity relations from \citet{2021ApJ...912..144M,2022ApJ...931..131M}. Bottom panel: Metallicity distributions of top panel, softened using the kernel density estimation (KDE) method (solid lines), superimposed on the spectroscopic metallicity distribution of RGB stars from \citet{2008ApJ...685L..43K}, dashed line. See text for full details.}
\label{fig:PLI_metal_vs_K} 
\end{figure}

To estimate the metallicity of each RRL star, we used the inverse of the PLZ relation in the $I$ band (PLI), following \citet{2015MNRAS.454.1509M,2016MNRAS.461L..41M, 2021MNRAS.508.1064M, 2016AJ....152..170B,2018MNRAS.479.4279M}. We calculated the absolute magnitude, \textit{${M_I}$}, of each star using the value \textit{${(m - M)_o}$} = 21.69 ${\pm}$ 0.05 derived in the previous section, since it is independent of metallicity. Next, using these absolute magnitudes and inverting the PLI relation, we derived individual [Fe/H] for all the RRLs. 

We also calculated the metallicity of the RRL stars, taking advantage of the recent calibration of period-Fourier-metallicity relations \citep{2021ApJ...912..144M,2022ApJ...931..131M}. These relations were based on the linear relationship that connects the RRL's [Fe/H] abundance with period and a combination of low order parameters in the Fourier decomposition of the star's light curve in the V band, through the phase parameter \textit{${\phi_{31}}$ = ${\phi_{3}}$ - 3${\phi_{1}}$}, as demonstrated by \citet{1996A&A...312..111J} for RRab, and by \citet{2007MNRAS.374.1421M} for RRc. 

The top panel of Figure \ref{fig:PLI_metal_vs_K} shows the histograms of the RRL metallicities obtained using the inverse of the PLI relations and the period-Fourier-metallicity relations. The global and separate versions of the PLI from \citetalias{2015ApJ...808...50M} are shown in red and blue, respectively, while the relation from \citetalias{2019MNRAS.490.4254N} is shown in green, and the solid grey line displays the results with the period-Fourier-metallicity ratios for RRab and RRc derived by \citet{2021ApJ...912..144M,2022ApJ...931..131M}. Table \ref{tab:RRLs_Metal_median} summarises the mean and $\sigma$ of the distributions obtained with the four methods used.  
In general, the mean values of the PLI-derived metallicities are more metal-rich than the spectroscopic metallicities, with a similar dispersion. The Fourier-derived metallicities are shifted to metal-poor values and present a slightly wider dispersion. The bottom panel of Figure \ref{fig:PLI_metal_vs_K} shows the same metallicity distributions superimposed on the spectroscopic metallicity distribution of RGB stars from \citet{2008ApJ...685L..43K}, shown in dashed black. All distributions were softened using the KDE \citep{silverman1986density} method, using the $\sigma$ of the metallicity of each star as the smoothing parameter.  
Note that the PLI technique is prone to possible systematics introduced by the galaxy distance. However, the spread in metallicity is very solid, since it is independent of the galaxy distance. It is worth mentioning the remarkable similarity found between the width of the PLI metallicities and the spectroscopic one. On the other hand, the Fourier technique is very sensitive to the quality of the light curves, which can generate significant uncertainties in the individual metallicity values. This may be reflected in the shift of the median metallicity and in the larger dispersion compared to the spectroscopic values. Nevertheless, we can consider that our results agree reasonably well with the existing spectroscopic metallicities, even considering that we are not comparing the same stellar populations, as the spectroscopic study was based on RGB stars.  

\begin{table}
\centering
\caption{Mean\ and\ standard deviations\ of\ the\ metallicity\ distributions\ of\ RRL\ stars.}
\label{tab:RRLs_Metal_median}
    \begin{tabular}{lccc}
    Method    &	Mean  &	SD   \\
    \hline
    \ PLI \citetalias{2015ApJ...808...50M} Global & --1.92   & 0.53  \\	
    \ PLI \citetalias{2015ApJ...808...50M} FU-FO  & --1.95  & 0.52  \\
    \ PLI \citetalias{2019MNRAS.490.4254N}	& --1.87  & 0.39  \\	
    \ Fourier	& --2.22 & 0.65  \\	
    \ Spectroscopic (1)	& --2.08 & 0.46  \\	
    \hline
    \end{tabular}
    \tablebib{
   (1) \citet{2008ApJ...685L..43K}}
\end{table}

\begin{figure}
\raggedright
\includegraphics[width= \columnwidth]
{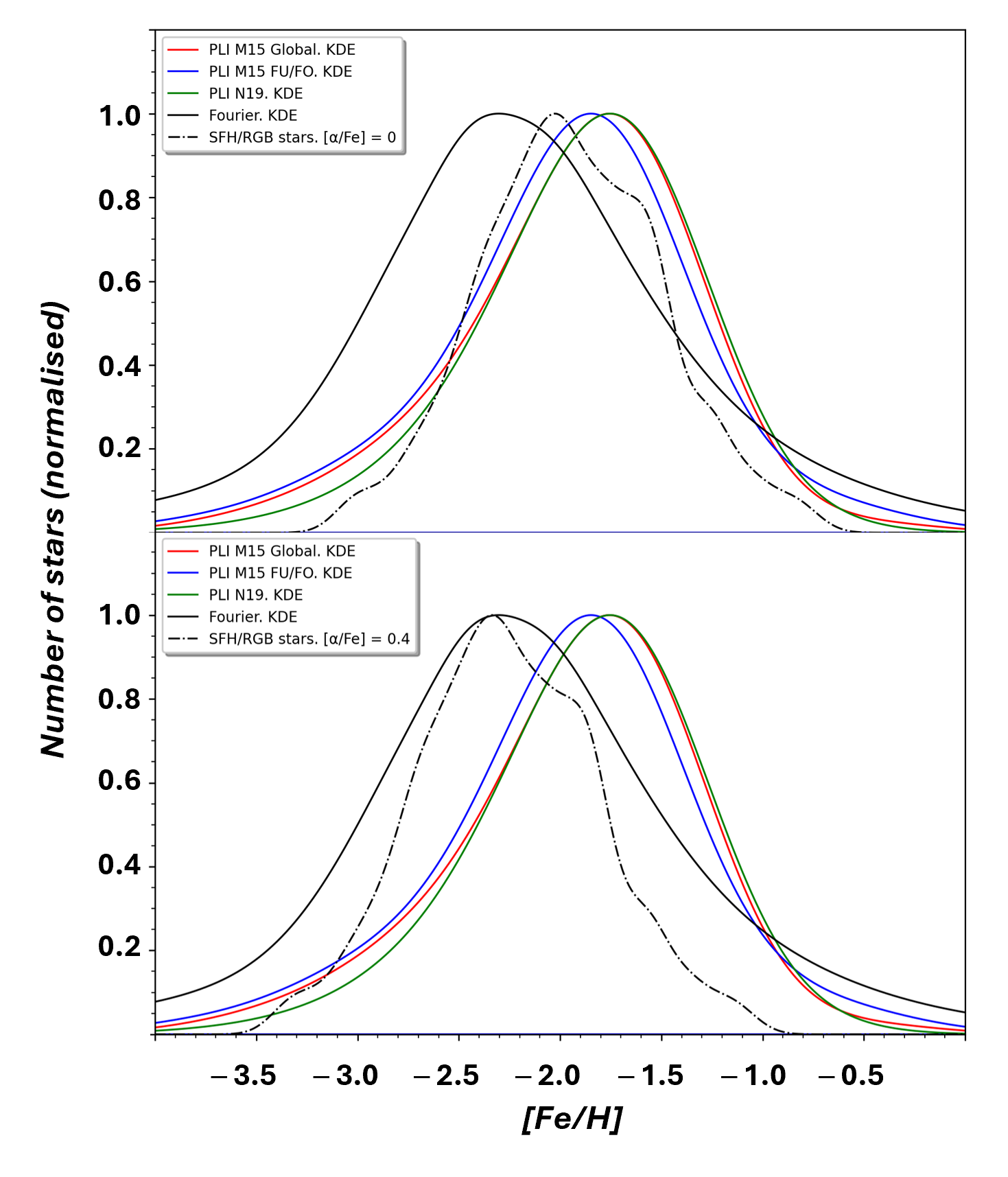}   
\caption{Comparison of metallicity distributions of CVnI RRLs with those obtained from the RGB stars of the SFH solution obtained by Pérez-García et al. (2026, accepted). Top panel: SFH solar--scaled metallicity distribution. Bottom panel: SFH $\alpha$-enhanced ([$\alpha$/Fe]=0.4) metallicity distribution. See text for full details.}
\label{fig:PLI_metal_vs_SFH} 
\end{figure}

In a companion paper, Pérez-García et al. (2026, accepted) derived the SFH of CVnI using CMD fitting techniques combined with the BaSTI-IAC library. They obtained the global metallicity distribution
([Z/H]) of the galaxy’s stellar population by considering a solar-scale mixing scenario. Thus, in that case, the global metallicity [Z/H] is equivalent to [Fe/H] and could be directly compared with the metallicity distribution of the RRLs. However, taking as a reference the study of $\alpha$-element abundance of 80 RGB CVnI stars carried out by \citet{2013ApJ...767..134V}, the purely solar-scale scenario may not be entirely representative of the galaxy’s actual population. Therefore, we also compared the metallicity distribution of the RRLs with an [Fe/H] corresponding to an MDF obtained in an $\alpha$-enhanced scenario ([$\alpha$/Fe] = 0.4). To convert the global metallicity [Z/H] to [Fe/H] for this pure $\alpha$-enhanced population, we used Table 2 from \citet{2021ApJ...908..102P}. This table lists the correspondence of [Fe/H] in an [$\alpha$/Fe] = 0.4 scenario to the global metallicity for a set of discrete values. Noting that the difference between the two values is always equal to 0.3 dex for the range of metallicity present in the galaxy, to convert the MDF to [Fe/H] in the $\alpha$-enhanced scenario, we directly added −0.3 dex to each [Z/H] value.

Figure \ref{fig:PLI_metal_vs_SFH} shows the comparison between the metallicities of RRL stars and RGB stars (to properly compare with the spectroscopic study previously analysed) of the SFH solution, assuming the aforementioned solar-scaled and $\alpha$-enhanced scenarios. Interestingly, the SFH distribution fits well the PLI metallicities for the purely solar-scaled population and, in contrast, fits better the Fourier metallicities when considering the population of the galaxy purely $\alpha$-enhanced. This could suggest that the galaxy’s population is composed of stars with a mixture of metallicities distributed between both $\alpha$-mixing scenarios. In any case, there is a remarkably good agreement between the width of the SFH and the RRL distributions\footnote{The SFH curves are smoothed histograms using KDE with a dispersion simulated from the spectroscopic metallicities following \citet{2024A&A...687A.168G}: adding a normal noise distribution to the metallicities of the stars, with a standard deviation equal to the square root of the quadratic difference of the spectroscopic sigma ($\sigma$ = 0.46) minus the SFH estimated sigma ($\sigma$ = 0.16)}. 
In general, it can be concluded that the metallicity results of the RRLs agree well with previous studies of the galaxy and with SFH metallicities, showing a fundamentally metal-poor population, having [Fe/H] = -2.0 dex with a dispersion of $\pm$ 1.1 dex. 

\subsection{Gradients of the RRL stars}\label{sec:Gradients}

\begin{figure}
\raggedright
\includegraphics[width= \columnwidth]
{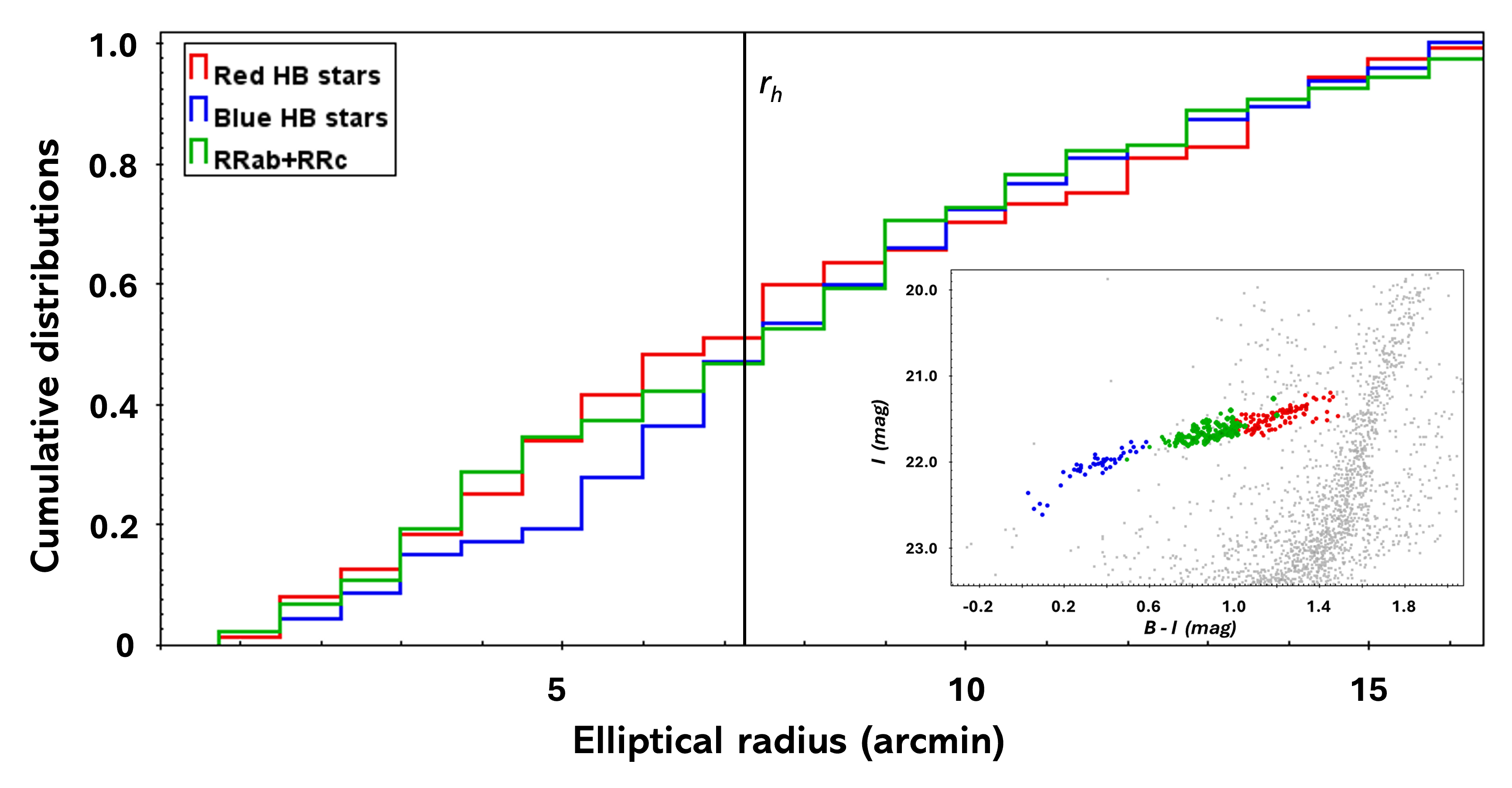}   
\caption{Cumulative distribution of blue HB, red HB, and RRL stars versus the elliptical radius. The inserted plot shows the selection of stars as blue HB and red HB made in the \textit{(I, B-I)} CMD, with the RRL stars in green. The vertical black line at 7.2 arcmin marks the half-light radius of CVnI.}
\label{fig:HB_index_stars_with_cumulative} 
\end{figure}

\begin{figure}
\raggedright
\includegraphics[width= \columnwidth]
{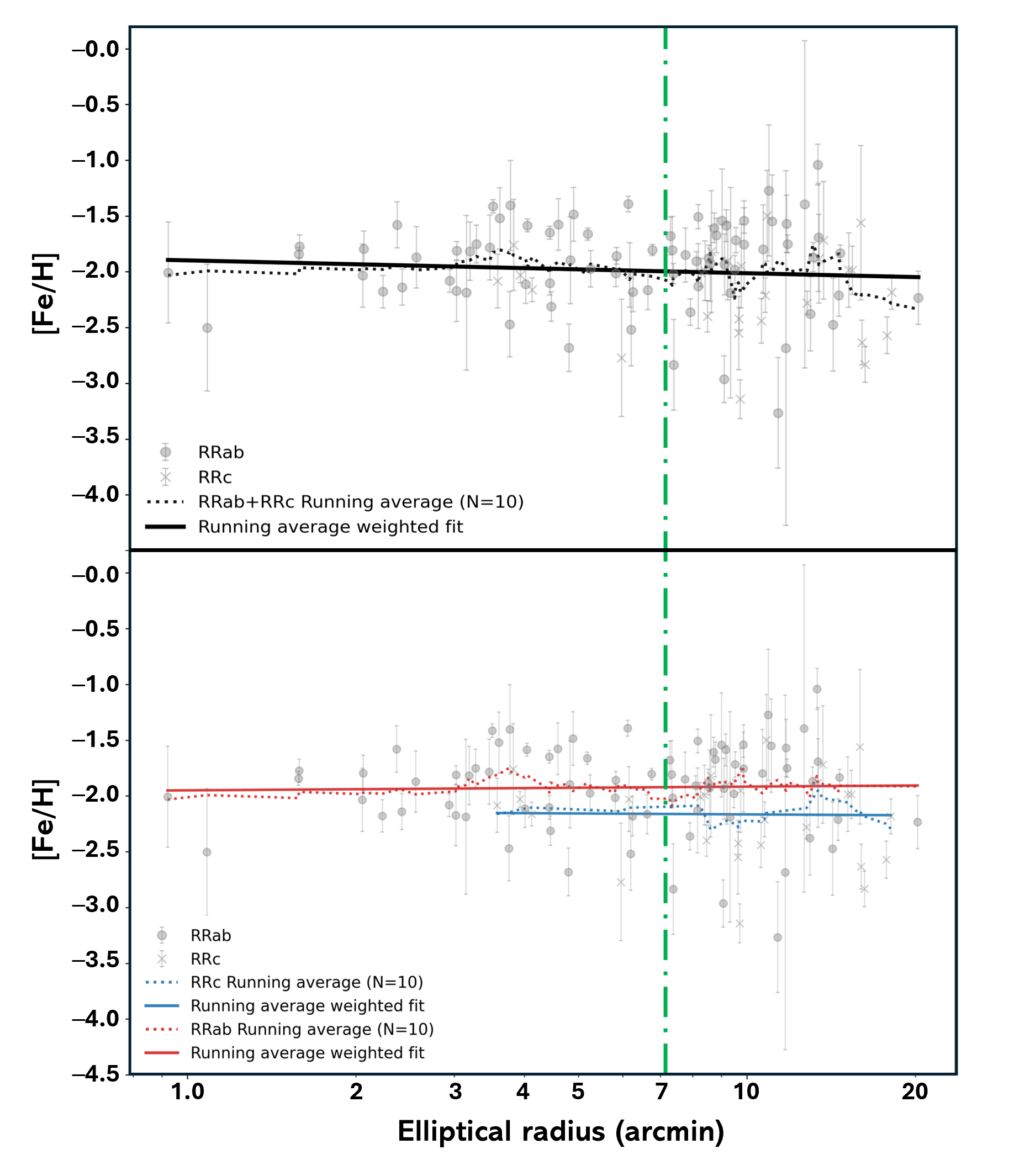}   
\caption{Running average of RRLs [Fe/H] vs elliptical radius. In both panels, the grey symbols represent the mean [Fe/H] value of the RRab (dots) and RRc (crosses) stars with good light curves versus elliptical radius. In the top panel, the dotted black line indicates the running average (N = 10) of the points, and the solid black line indicates the weighted linear fit to the running average values. A mild negative gradient is observed. In the bottom panel, the dotted red and blue lines indicate, respectively, the running average of the metallicity of RRab and RRc stars separately, and the solid red and blue lines indicate the weighted linear fit to these running average values. No significant gradient for the metallicity-radius relation is observed for RRab and RRc stars separately. The dash-dotted green line indicates the position of the galaxy’s half-light radius. (see text for full details). }
\label{fig:FeH_vs_Rellip}
\end{figure}

\begin{figure}
\raggedright
\includegraphics[width= \columnwidth]
{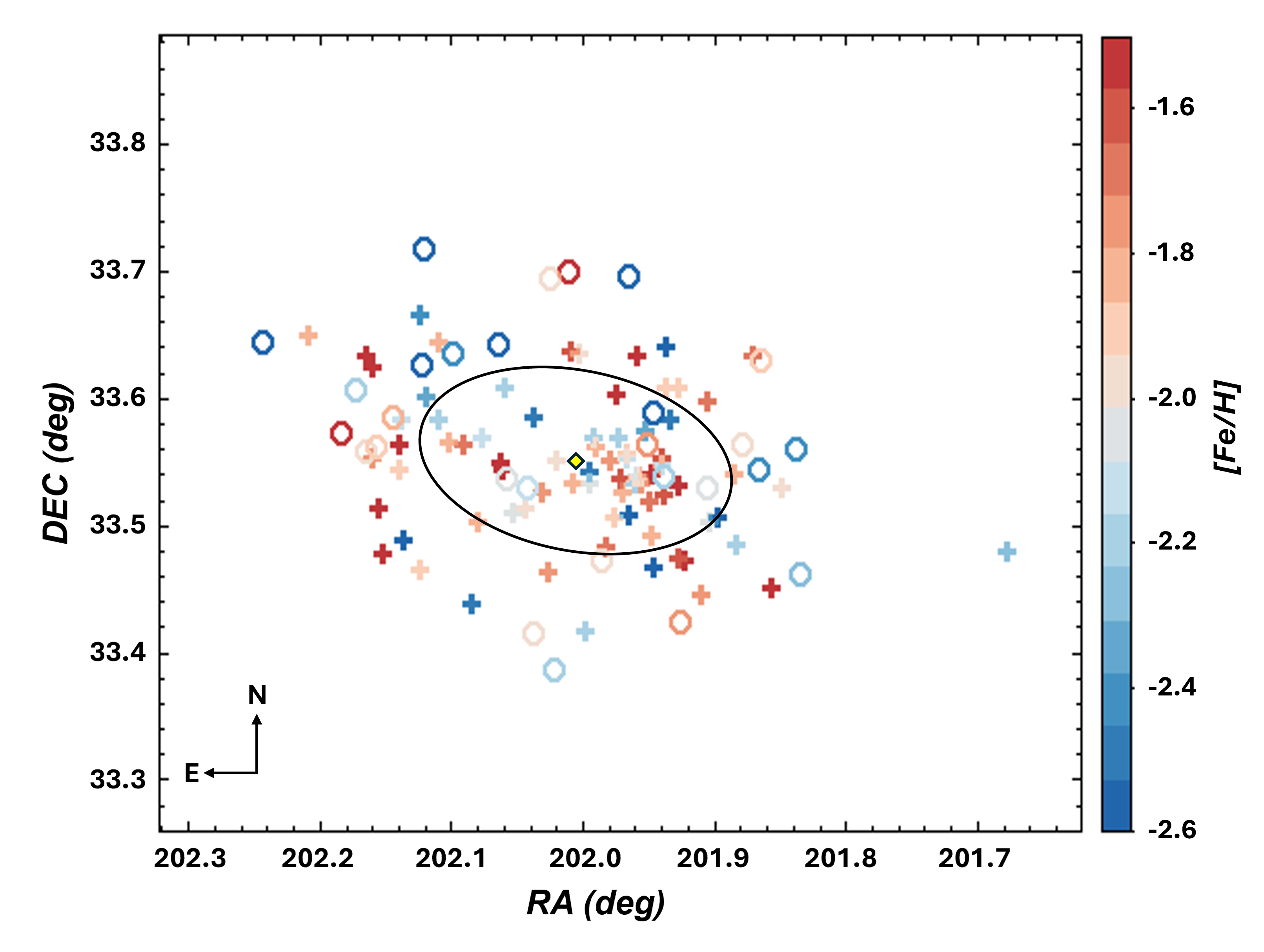}   
\caption{Spatial distribution of RRL stars of CVnI coloured by metallicity. RRabs are marked as crosses and RRcs as open circles. RRab stars show a homogeneously distributed metallicity all over the galaxy and predominate inside the half-light radius, whilst RRc stars, which are more metal-poor, are mainly located in the outermost regions. With the exception of the apparent over-density of RRab to the west of the galaxy’s centre, there are no other apparent regions that have a significant concentration of stars.}
\label{fig:RA_DEC_FeH}
\end{figure}

The presence of spatial and/or metallicity gradients in CVnI has been the subject of a lively debate in the recent literature. The hypothesis of the possible existence of subpopulations with different ages or metallicities has been reinforced by the identification of groups of stars with different kinematic properties \citep{2006MNRAS.373L..70I} or spatial distributions \citep{2012ApJ...744...96O}. In contrast, the derived SFH of CVnI in Pérez-García et al. (2026, accepted), suggests the presence of a dominant old population with a peak of star formation at around 11.8 Gyr and with a mean metallicity of [Fe/H] $\sim$ $-$2.07 dex. No substructures associated with multiple bursts of star formation have been detected with the existing data.

We first investigated the spatial morphology changes of HB stars. Figure \ref{fig:HB_index_stars_with_cumulative} shows the cumulative distribution of variables compared to the blue and red HB stars. In both cases, the stars were selected by visual inspection, taking care to include stars within the HB’s magnitude range, particularly on its red side. The plot shows that the three samples have very similar concentrations, as proved by the mostly overlapped histogram. Nevertheless, in the range between $\sim$3 and $\sim$7 arcmin, there seems to be a lack of blue stars relative to the other ones. This could point to the existence of a slight radial gradient in the HB’s morphology: the reddest stars would be more concentrated towards the centre. However, this does not imply the existence of age or metallicity subpopulations concentrated in specific regions of the galaxy; rather, it is a situation commonly found in nearby dSph galaxies (\citep{2001AJ....122.3092H,2003AJ....126..218M}), where the distribution of the youngest stars is explained by an ‘outside-in’ scenario.

To evaluate the possible existence of metallicity gradients, we investigated how the mean [Fe/H] value of the stars varies as a function of elliptical radius. We obtained the [Fe/H] for each RRL as the mean of the metallicities derived using the methods described in  Sect. \ref{sec:Metal}. Following \citet{2021MNRAS.508.1064M}, we grouped the stars with good light curves into groups of ten according to radius, and calculated a running average of the metallicity, both for the RRLs as a whole and for each type (RRab and RRc) separately. Figure \ref{fig:FeH_vs_Rellip} shows how the running average varies with the elliptical radius in both cases. For the RRLs as a whole, a weighted linear fit to the data (using the standard deviation of the running average at each point as the weight) suggests that there is a mild negative gradient, with  $\Delta$[Fe/H] $\sim$ $-$0.1 dex/$r_h$ \citep[being $r_h$ = 474 parsec, 7.2 arcmin, ][]{2018ApJ...860...66M}. This linear fit is statistically significant (with a p value of $\sim$ 0.02), which would indicate a relationship between metallicity and the galactocentric radius. In contrast, the weighted regression fits for each star type separately (using the same weighting criteria as for the overall RRLs) show that in none of the cases is there a significant gradient in metallicity with radius. Furthermore, neither of the two fits is statistically significant (p $\sim$ 0.77 for RRab stars and p $\sim$ 0.69 for RRc stars). We repeated these calculations using running averages of different widths, obtaining equivalent results in all cases. As a further verification, we analysed the metallicity of each RRL related to its spatial location (in RA/DEC). Figure \ref{fig:RA_DEC_FeH} shows that RRab stars have a generally homogeneous distribution of metallicity all over the galaxy, and predominate inside the half-radius of the galaxy. In contrast, RRc stars, which are more metal-poor, tend to be located in the outermost regions.

Taking these results into account, it is reasonable to conclude that the apparent gradient in the metallicity observed across the entire RRL population is related to the different spatial distributions of RRab and RRc stars, rather than to an intrinsic metallicity gradient. The location of metal-poor RRc stars mainly in the outer regions of the galaxy (beyond $r_h$) is consistent with the radial cumulative distribution of HB stars previously cited, and is what would generate an apparent gradient in the overall metallicity of the RRLs.

\subsection {Peculiar variable stars}\label{sec:peculiar_variable_stars}

\begin{figure*}
\centering
\includegraphics[width= \textwidth]
{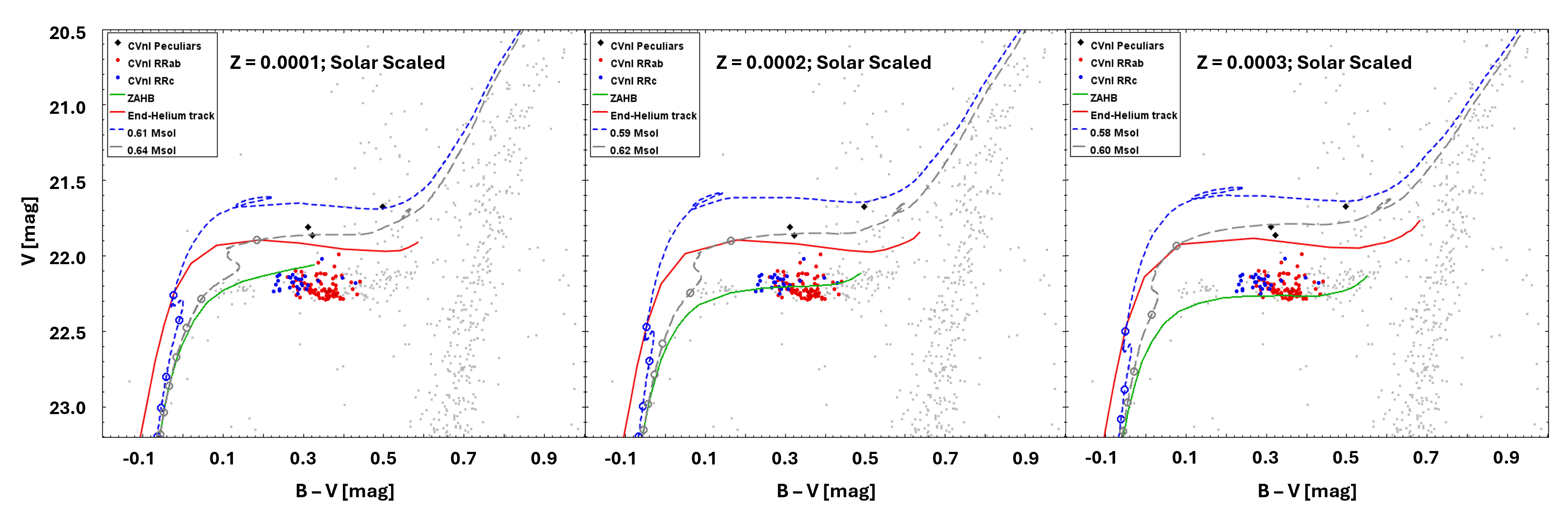}   
\caption{Analysis of the CMD positions of the three peculiar CVnI variables. We compared the positions of the three peculiar CVnI variables with the solar-scaled evolutionary tracks from the BaSTI-IAC library for three selected metallicities. Left panel, comparison made for Z = 0.0001 ([Fe/H] $\sim$ $-$2.2); centre panel, comparison made for Z = 0.0002 ([Fe/H] $\sim$ $-$1.9); right panel, comparison made for Z = 0.0003 ([Fe/H] $\sim$ $-$1.7). In each of them, the plots show the ZAHB curve (solid green line), the He-exhaustion curve (solid red line), and the evolutionary tracks corresponding to the masses that best fit the positions of the peculiar stars in the (B--V,V) plane (dashed blue and black lines). The open circles mark the points at which the He content in the core decreases by 10$\%$. In all cases, the peculiar stars are best fitted to evolutionary tracks in the range of 0.58 to 0.64 M$_{\odot}$ and lie beyond the He-exhaustion point. See the text for a full explanation.} 
\label{fig:Peculiar_tracks} 
\end{figure*}

\begin{figure}
\raggedright
\includegraphics[width= \columnwidth]
{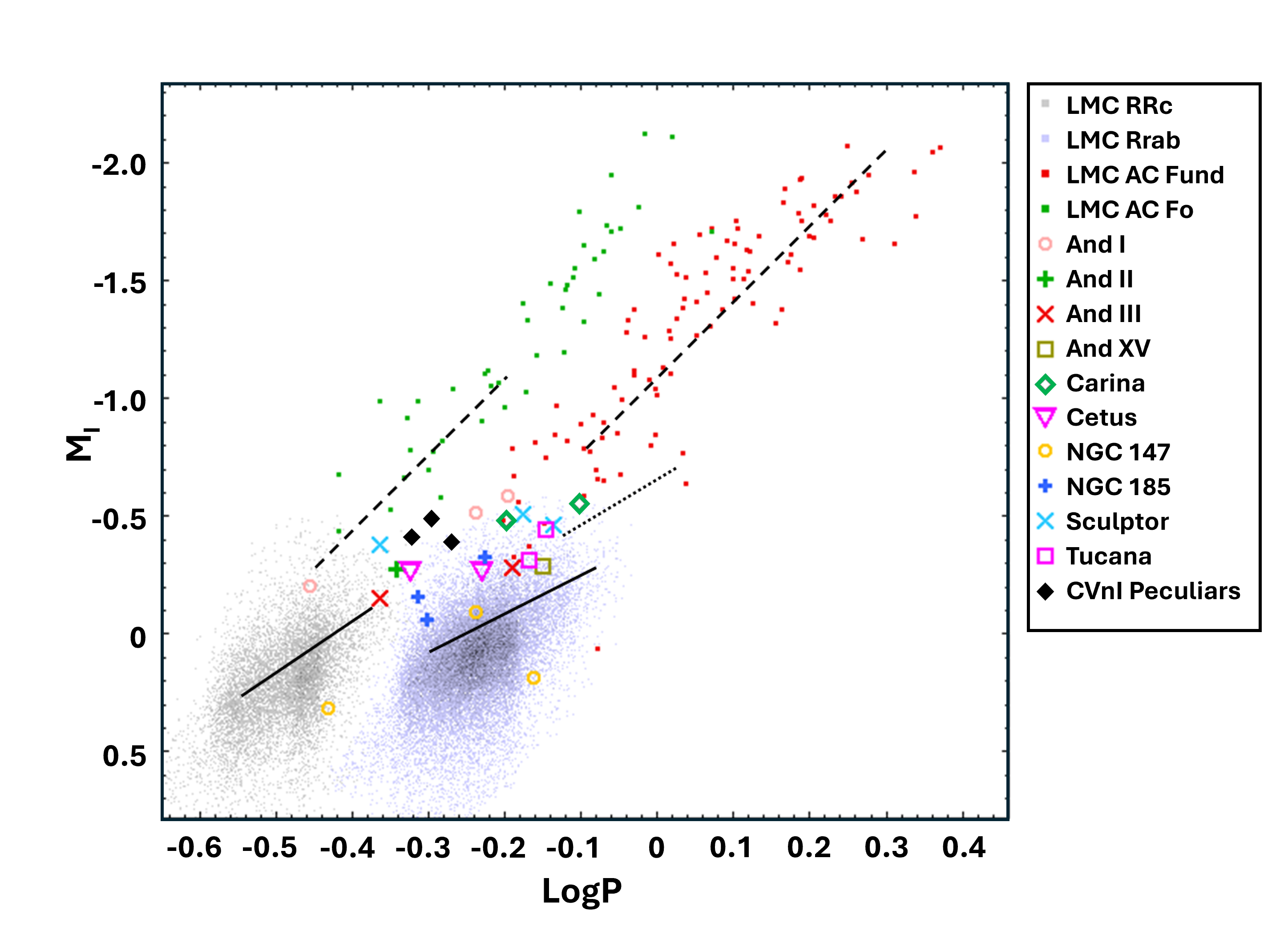}  
\caption{PLI diagram showing the CVnI peculiar stars together with a sample of potential peculiar stars of other dwarf galaxies of the LG. The solid black lines display the PLZ relations for RRL stars from \citetalias{2015ApJ...808...50M}, the dashed black lines display the PLZ relations for ACs from \citet{2014MNRAS.437.2307R}, and the dotted black line displays the PLZ relation for T2C from \citet{2024A&A...685A..41S} The small purple, grey, red, and green points indicate the LMC RRab, RRc, AC fundamental pulsators and AC first-overtone pulsators (respectively) identified in the Large Magellanic Cloud (LMC) by the Optical
Gravitational Lensing Experiment (OGLE-IV).}
\label{fig:Peculiars_PLI} 
\end{figure}

The evolution of a low-mass star until it becomes an RRL has been extensively discussed in the literature \citep[see e.g.][and references therein]{1985FCPh....9..317C, 1985RPPh...48.1235C, smith2004rr, salaris2005evolution}. As a brief sketch, an RRL is generally characterised by having entered the main sequence with a mass of approximately 0.8 M$_{\odot}$. After consuming the hydrogen in its core, it evolves towards the RGB until it reaches the RGB tip. At this point, the core reaches a temperature sufficiently high to ignite the He fusion explosively (helium flash), 
in a partially electron-degenerate He core. The He-burning process is then activated, and the star evolves to the zero-age horizontal branch (ZAHB). During the RGB phase, the star will have lost part of its mass, so upon reaching the ZAHB, its mass will be between 0.6 and 0.7 M$_{\odot}$. In this new stage, if the star reaches the HB within the bounds of the instability strip it will begin to pulsate as an RRL. However, the HB is a fast evolutionary phase, and the star will rapidly consume the central He, at which point the core will contract again. The adjacent layers will heat up and trigger He fusion, causing the star to increase its luminosity and decrease its temperature, moving upwards and towards the red part of the HB, to exit the instability strip and, therefore, cease pulsating. Other types of variable stars, such as ACs, also pass through the instability strip, but their progenitors have higher masses \citep[between 1 and 2.2 M$_{\odot}$, see e.g.][]{2025A&A...700A.201M}, and their average magnitudes are significantly greater than those of RRLs.
 
In Sect. \ref{sec:descript_and_char}, we classify the variable stars CVnI V27, V46, and V90 as peculiar due to their ambiguous position in the diagrams commonly used in the study of variable stars: too bright in the (B--V, V) CMD to be RRLs, but too faint to be ACs\footnote{Although it is possible that these stars are brighter due to crowding, there is no clear evidence in the images that they suffer from blending.}, and situated in a sort of undefined zone in the Bailey and PLI diagrams. We therefore investigated their evolutionary status by comparing their position in the (B--V, V) plane with the He-burning stellar models from the BaSTI-IAC library\footnote{http://basti-iac.oa-abruzzo.inaf.it/} \citep{2018ApJ...856..125H}. Figure \ref{fig:Peculiar_tracks} shows this comparison for Z = 0.0001 ([Fe/H $\sim$ $-$2.2), Z = 0.0002 ([Fe/H $\sim$ $-$1.9), and Z = 0.0003 ([Fe/H $\sim$ $-$1.7), corresponding approximately to the lower, central, and upper values of the metallicity range derived for CVnI RRLs in Sect. \ref{sec:Metal}. In all three cases, we found that the peculiar stars are best represented by a model with a mass close to 0.6 M$_{\odot}$, with a mild dependency on metallicity. Open circles on the HB track mark different levels of He abundance in the core, in steps of 10\%. The plot clearly shows that the best models correspond to stars that start their HB evolution on the blue side of the HB, and intersect the IS after the end of core-He consumption, marked by the red line. This suggests that the peculiar stars are evolving towards the asymptotic giant branch (AGB) and, due to their mass on the ZAHB, two of them are currently passing through the IS, whilst V27 is, according to this interpretation, about to leave this region. Indeed, it appears to be very close to red edge of the IS (see Fig. \ref{fig:CMD_Vars}). Interestingly, we can speculate that this star will stop pulsating on a relatively short timescale on its way to the AGB (considering that the passage through these phases is brief on the timescale of a star’s life). 

The results of these comparisons are consistent with these stars being classified as post-early asymptotic giant branch (PEAGB) stars. This classification includes Type II Cepheid variables (T2C), such as BL Herculis (BLH) and W Virginis (WV) as referred to in \citet{2020A&A...644A..96B}. Typically, these stars evolve off the ZAHB into the red region of the CMD \citep{1974ApJ...193..177G, 1976ApJ...204..116G, 1985MmSAI..56..169G}. During this evolution, these stars are in a phase of hydrogen and helium burning \citep{salaris2005evolution}, and cross the instability strip at luminosities brighter than those of typical RRLs. This higher luminosity, combined with their lower mass compared to RRLs, results in a longer pulsation period (P < 5 days for BLH stars and 5 < P $\leq$ 20 days for WV stars). However, the three peculiar stars in CVnI do not exhibit this characteristic, as their periods are short, lying between values corresponding to RRab and RRc stars (see Figure \ref{fig:PLIo}). Furthermore, for three PEAGB stars to be found in a single galaxy as small as CVnI, it would be necessary -- merely as a matter of volume -- to have a very extreme and very blue HB, a situation that does not occur in the galaxy either.

We analysed what other types of stars might explain the three peculiar stars in CVnI. One possibility is that they are ‘stripped’ stars; that is, stars that have lost a substantial part of their outer layers before reaching the HB. These stars typically evolve towards the blue end of the HB, and along the way they may cross the instability strip, becoming pulsators, slightly above the HB on the CMD, as their core is more exposed and their luminosity is greater than genuine RRLs. Stars that were born in a binary system may undergo mass transfer leading to the loss of their outer envelope, and the first case of this type was documented by \citet{2012Natur.484...75P}. This study demonstrated that the star OGLE-BLG-RRLYR-02792, initially classified as an RR Lyrae, was in fact a star belonging to a binary system that had lost mass to its companion until it was reduced to 0.26 M$_{\odot}$, and therefore could not be considered a classical RR Lyrae. Subsequently, \citet{2017MNRAS.466.2842K} generalised the study of such cases, referred to as binary evolution pulsators (BEPs), by simulating 500,000 high-metallicity binaries, and concluded that BEPs can be misclassified as genuine classical pulsators, and as such could be mistaken for genuine RRLs or classical Cepheid variables at rates of 0.8 and 5 per cent respectively. Once again, we find that the CVnI case does not fit the expected percentages of occurrence for this type of star, as the existence of three such stars represents a percentage approximately four times higher than that expected according to \citet{2017MNRAS.466.2842K}. 

As a final scenario, we assessed the possibility that the three peculiar stars might actually be CVnI 'field' RRL stars, belonging to the extended halo of the galaxy. Their brightness would place them at most $\sim$0.5 mag (in distance modulus) from CVnI, still much closer to it than to the MW's halo. The spatial location of two of them, V27 and V90 -- clearly separated from the rest of the RRLs and far from the galaxy’s $r_h$ -- would seem to support this hypothesis. They could be remnants of some accretion event that occurred in the far past of CVnI history. Furthermore, this interpretation would make their existence much more likely than in the previous scenarios: for the FOV used, the required physical density to find three stars of this type is not that high if at the CVnI distance, and all three could be related to the same accretion event. However, it is important to note that no information is available on possible accretion events in the galaxy, so this scenario would remain a hypothesis yet to be proven. 

A possible way to clarify the real nature of these peculiar stars could be the analysis of their period derivatives. Stars evolving to the red side of the HB would have positive derivatives (their density is diminishing as they are expanding and, so, their periods tend to be longer), whilst stars evolving to the blue HB would have negative period derivatives \citet{2017MNRAS.466.2842K}. In both cases, the period derivatives of PEAGBs and 'stripped' stars would be greater than those of RRLs, at least an order of magnitude for PEAGBs and even faster for stripped stars. Unfortunately, we do not have enough observation epochs to evaluate the period derivatives of the three peculiar variables. Consequently, a more precise classification of them remains uncertain (they are simply classified as ‘peculiar’ in a generic sense).  

However, given that it could be considered unlikely to find three such cases in a galaxy with a relatively low mass such as CVnI, we analysed other examples of peculiar stars identified in other LG galaxies. Figure \ref{fig:Peculiars_PLI} shows the PLI diagram\footnote{The diagram also includes, as a visual reference, the RRL and AC stars identified in the Large Magellanic Cloud (LMC) by the Optical Gravitational Lensing Experiment \citep[OGLE-IV;][]{2015AcA....65..233S, 2016AcA....66..131S}, adopting the true distance modulus of \citet{2019Natur.567..200P}, $\mu$$_{0}$ = 18.477 mag, together with a representative reddening E(B−V) = 0.127, consistent with RRL field estimates in the LMC \citep[e.g.][]{2020ApJ...889..179G}.} for 25 stars in 11 galaxies (including CVnI). Solid lines display the theoretical relations from \citetalias{2015ApJ...808...50M}, while dashed lines plot the relations for ACs  \citep{2014MNRAS.437.2307R}. The dotted line shows the PLI for T2C stars from \citet{2024A&A...685A..41S}. The figure shows that this sample of peculiar stars, all selected to be brighter than RRL stars in the CMD, also appears in an intermediate region of the PLI diagram, where there is no clear fit to any of the RRL models, AC models, or BL Her stars. Therefore, their existence may not be so uncommon. The lack of attention paid to these stars could be related to a classification bias. Given their position on the CMD, a few tenths of magnitude above the HB, these stars maybe have been interpreted as evolved RRL stars, and may have been overlooked. A comprehensive reanalysis of a larger sample of galaxies, in particular related to the HB morphology and the presence of blue HB stars, is required to better understand the nature of these variables.

\section{Summary and final remarks}\label{sec:summary}

We conducted a detailed and in-depth study of the variable star population of the CVnI galaxy, using ground-based $BVI$ photometry. Analysing the properties of RRL and AC variable stars, the main results of this work are as follows:\\
$-$ We detected 111 variable stars: 105 RRL, one AC, three evolved RRLs, and two in the field. Of them, 82 of the RRLs, the AC, the three peculiar stars, and one of the field stars are new discoveries. \\
$-$ Using both period-Wesenheit and PLI relations, we estimated the distance to CVnI, obtaining similar results in all cases and in agreement with the values published to date. Our final result is $(m - M)_0$=21.69 $\pm$ 0.05 mag. \\
$-$ We calculated the metallicity distribution of RRL stars using the inverted PLI relation with different parametrisations, and the period-\textit{${\phi_{31}}$}-metallicity relation. The results obtained are in good agreement with previously published spectroscopic studies and recent photometric studies.  
\\ 
$-$ We found no evidence of an intrinsic metallicity gradient in RRL stars, suggesting that this may extend to the entire population of the galaxy, given the extent of the area covered by the observations, about twice the half-light radius. \\
$-$ We identified three peculiar variable stars due to their positions in the CMD, Bailey, and PL diagrams. All three are consistent with being low-mass, metal-poor stars that became pulsators after consuming the helium in their cores. Various possible classifications have been analysed for them -- PEAGB stars,
stripped stars, or field RRLs of the galaxy — but they did not fit
well within any of these scenarios; consequently, a precise classification for them remains uncertain. Other similar stars have been found in a significant sample of dwarf galaxies in the LG, suggesting the need for a more in-depth study of these cases. 

Our work on the RRL stars in CVnI, combined with the study of their SFH derived in Pérez-García et al. (2026, accepted), completes the picture of CVnI evolution. The galaxy evolved in a relatively isolated environment, composed of a homogeneous population of old, metal-poor stars, with a longer period of star formation than other fast-type satellites of the MW, active enough to cause rapid enrichment of its interstellar medium.

\begin{acknowledgements}
P.P-G acknowledges support from the Agencia Estatal de Investigación del Ministerio de Ciencia e Innovación (AEI-MCINN) under grant 'At the forefront of Galactic Archaeology in the Gaia era: the chemical aspects' with reference PID2023-150319NB-C22/10.13039/501100011033. M.Mo., SC and G.F. acknowledge the INAF projects "Participation in LSST - Large Synoptic Survey Telescope" (LSST inkind contribution ITA-INA-S22, PI: G. Fiorentino), OB.FU. 1.05.03.06 and "MINI-GRANTS (2023) DI RSN2" (PI: G. Fiorentino), OB.FU. 1.05.23.04.02.
This research was supported by the International Space Science Institute (ISSI) in Bern/Beijing through ISSI/ISSI-BJ International Team project ID \#24-603 - "EXPANDING Universe" (EXploiting Precision AstroNomical Distance INdicators in the Gaia Universe). M.Mo. and SC acknowledge support from the project ``ASTRA: Across Space and Time: Relics \& Archaeology'' (P.I. M. Marconi) funded by INAF-Instituto Nazionale di Astrofisica. CG and MMo acknowledge support from the Agencia Estatal de Investigación del Ministerio de Ciencia e Innovación (AEI-MCINN) under grant
’At the forefront of Galactic Archaeology in the Gaia era: evolution of the luminous and dark matter components of the MW and LG dwarf galaxies in the Gaia era’ with reference PID2023-150319NB-C21/10.13039/501100011033. CG acknowledges financial support from the European Research Council (ERC-2024-AdG (ERC-2024-AdG "ChronoGal: Chronology of our Galaxy from Gaia CMD-fitting", Grant Agreement 101201412). Views and opinions expressed are, however those of the author(s) only and do not necessarily reflect those of the European Union or the European Research Council. Neither the European Union nor the granting authority can be held responsible for them. M.Marengo is supported by the National Science Foundation under grant No. AST-2407965. GB acknowledges partial support from the INFN InDARK project.
The Isaac Newton Telescope and its service programme are operated on the island of La Palma by the Isaac Newton Group of Telescopes in the Spanish Observatorio del Roque de los Muchachos of the Instituto de Astrof\'isica de Canarias. 
This research is based in part on data collected at the Subaru Telescope, which is operated by the National Astronomical Observatory of Japan. We are honoured and grateful for the opportunity of observing the Universe from Maunakea, which has the cultural, historical, and natural significance in Hawaii.
The authors wish to recognise and acknowledge the very significant cultural role and reverence that the summit of Maunakea has always had within the Native Hawaiian community. We are most fortunate to have the opportunity to conduct observations from this mountain.
\end{acknowledgements}

\bibliographystyle{aa}
\bibliography{PedroJPerez_bibtex_2.bib}

\begin{appendix}

\section{Identification process of variable star candidates}\label{sec:Var_ident_proc} 

The method cited in subsection \ref{sec:ident_and_class} for identifying potential variable stars ensures consistent UBVRI photometry across different observation campaigns.

Using Landolt’s stars \citep{1973AJ.....78..959L, 1983AJ.....88..439L,1992AJ....104..340L} to calibrate the instrumental photometry, it covers approximately 994 observation campaigns comprising around 5,000 nights of observations obtained with 55 different telescopes and some 160 combinations of telescope and instrument, totalling approximately 297,000 stars in 312 fields used as reference standards. These are known as the ‘Stetson Standard Fields’\footnote{Adopted by ESO as a photometric reference for FORS and VIMOS on the 8-metre telescopes and for the Wide-Field Imager on the ESO/MPI 2.2-metre telescope.}. This photometric system can be considered as identical to the Landolt system on average, with an accuracy better than 0.01 mag in each filter. Each new observation campaign is calibrated on average to this photometric system so that, in the worst-case scenario, the zero-point uncertainty of any given target field is unlikely to exceed 0.015 mag divided by the square root of the number of observation sessions involving that target.

For CVnI observations, our calibration procedures ensure that the 10 INT sessions are tied to the same photometric system, as the equipment is the same, and that the SOAR session and the Subaru session refer to zero points that differ by up to 0.015 mag for any given star (presumably less than that and, most likely, much less than that in the case of the average zero-point shift for many stars).

In the case of CVnI, 952 local standards were found in the B filter, with a median standard error of the mean magnitude of 0.0066 mag; 1025 standards in the V filter, with a median standard error of the mean of 0.0034 mag; and 1003 local standards in the I filter, with a median standard error of the mean of 0.0036 mag. The uncertainty of an image’s revised zero point is approximately equal to the standard error of a single measurement of a single star (of the order of 0.015 mag or less) divided by the square root of the number of local standards found within the area covered by that image. The images of CVnI available in the B photometric band contained a median of 141 (minimum 19, maximum 318) local standards; the V images contained a median of 116 (8, 325) local standards, and the I images contained a median of 104 (16, 325) local standards. Therefore, CVnI's individual images would have final adopted zero points with a precision better than 0.015 mag divided by the square root of a number ranging from 8 to 325 (and typically of the order of 100). In fact, based on the internal consistency of the results obtained, we estimate that the median uncertainty of the zero point for an individual frame was 0.0019 mag in B, 0.0018 mag in V, and 0.0024 mag in I. These uncertainties were included, star by star and image by image, as the stated error.

The Welch/Stetson variability index is used to select candidate stars \citep{1993AJ....105.1813W}. Specifically, for each star, the product of the index times its weight is calculated, where the weight is equal to the number of paired observations plus half the number of unpaired observations; this product is referred to as the ‘evidence’ for variability. The stars are then examined in descending order of ‘evidence’, and if a plausible light curve can be generated, that star is selected; otherwise, it is rejected as a candidate. The search is halted when the success rate becomes minimal. As the final step in the reduction, the zero point of each individual frame is checked against local standards within the target field, calibrated using the process described in the previous paragraphs. This final step ensures that all images are referenced to a common photometric system, regardless of the absolute accuracy of that system at a fundamental level.

\section{Light curves: RR Lyrae stars}\label{sec:lcv_rrl}
\FloatBarrier
$BVI$-band light curves of the RRL stars identified in CVnI. The $B$ and $I$ curves are shifted vertically by +0.75 and 0.75 mag, respectively, for clarity. The yellow background identify stars with good quality light curves.

\begin{figure}[H]
\centering 
\includegraphics[width= \columnwidth,height=1.05\columnwidth]{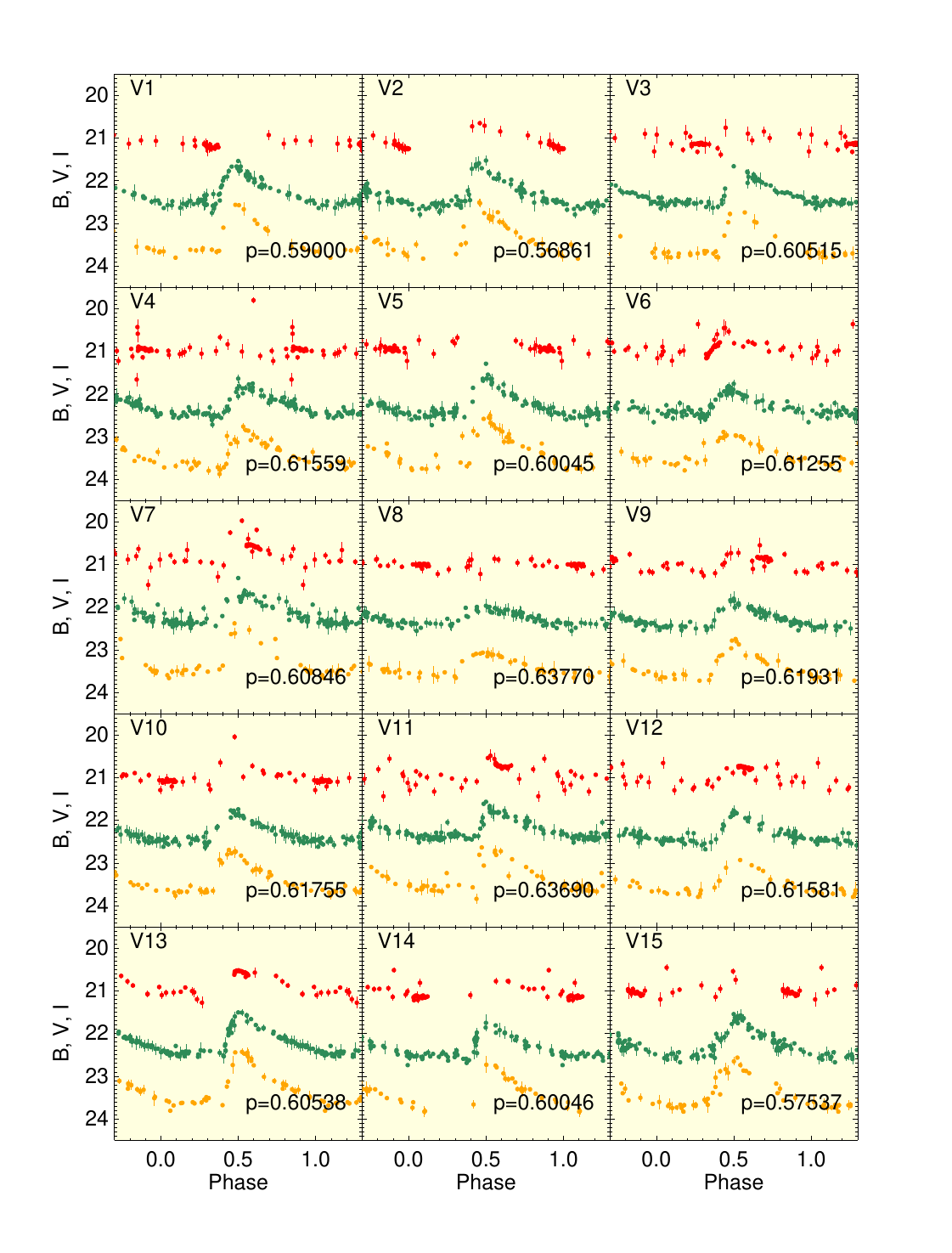}  
\caption{\textit{B} (bottom), \textit{V} (centre), \textit{I} (top)-band light curves for RR Lyrae stars in CVnI.}
\label{fig:RRL_LC_1} 
\end{figure}

\begin{figure}[H]
\includegraphics[width=1.\columnwidth,height=\columnwidth]{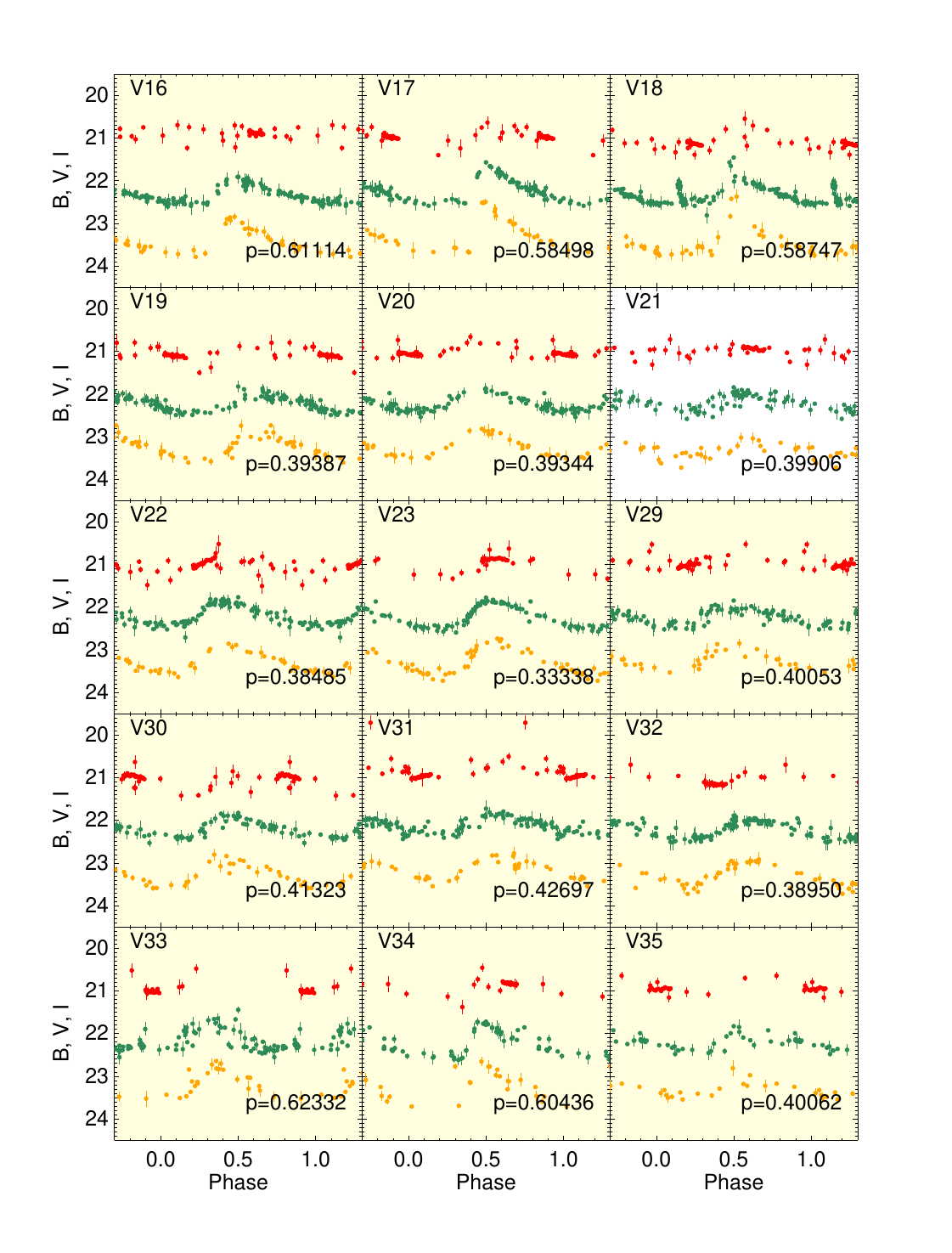}  
\caption{\ref{fig:RRL_LC_1} continued.}
\label{fig:RRL_LC_2} 
\end{figure}

\begin{figure}[H]
\includegraphics[width=1.\columnwidth,height=\columnwidth]{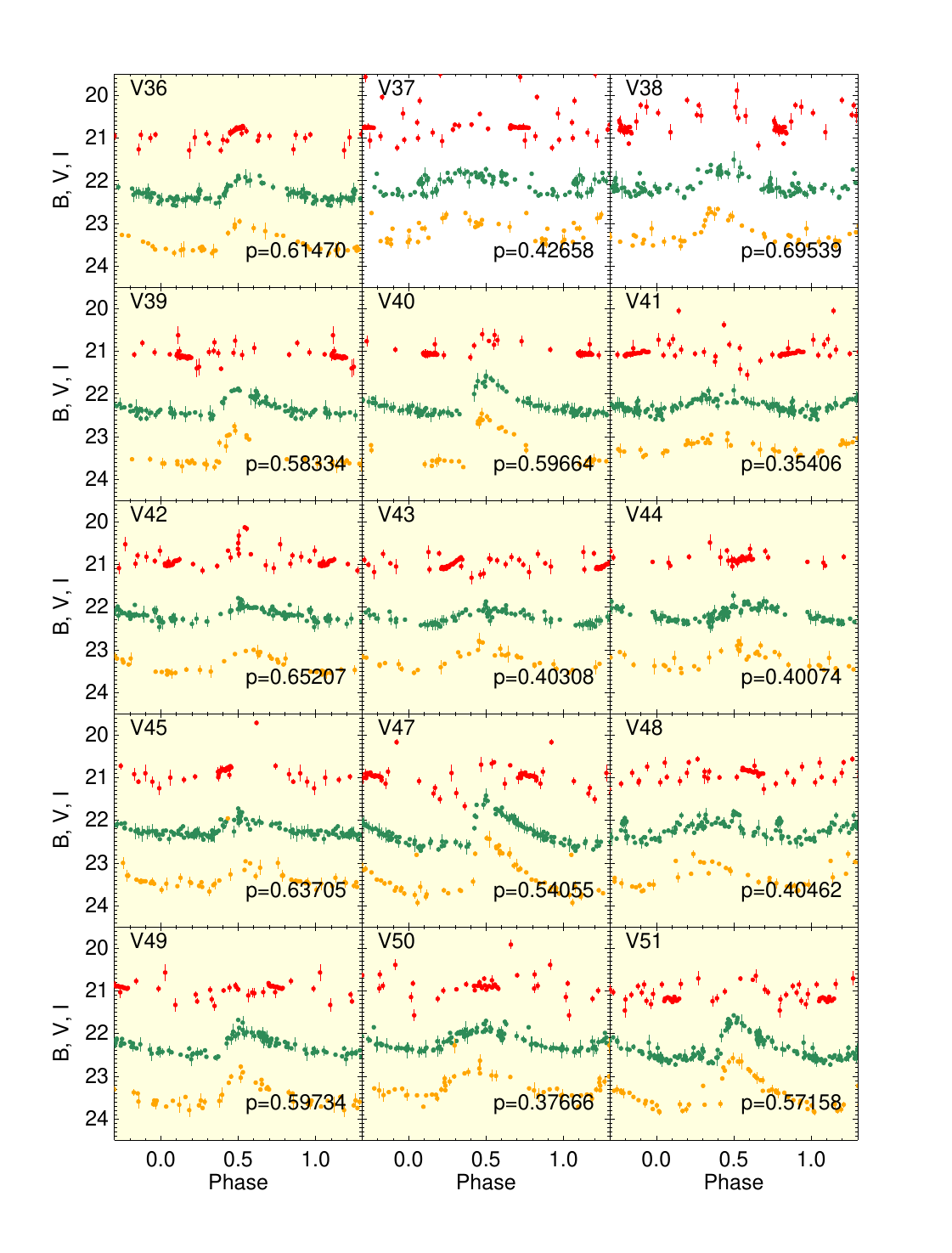}  
\caption{\ref{fig:RRL_LC_1} continued.}
\label{fig:RRL_LC_3} 
\end{figure}

\begin{figure}[H]
\includegraphics[width=1.\columnwidth,height=\columnwidth]{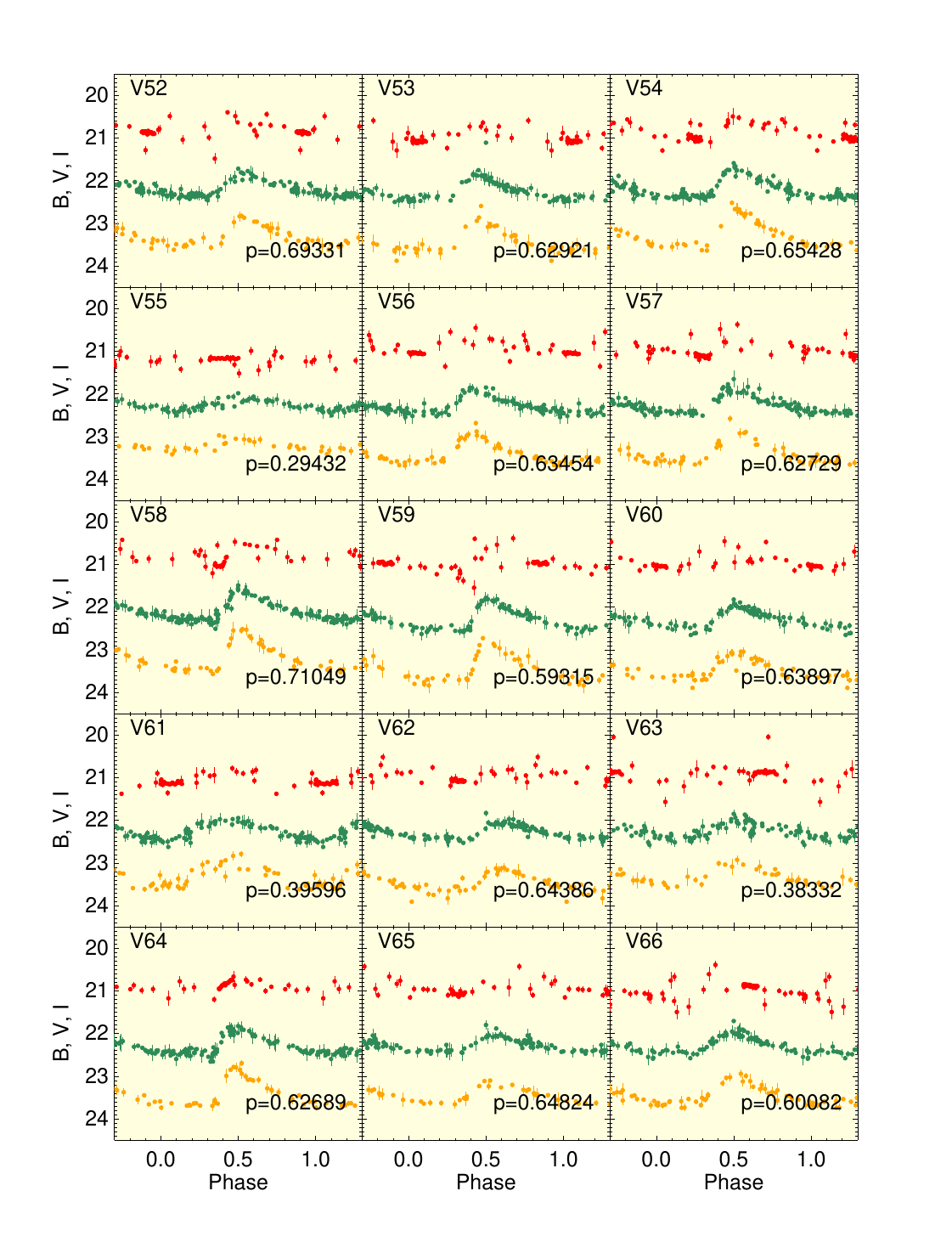}  
\caption{\ref{fig:RRL_LC_1} continued.}
\label{fig:RRL_LC_4} 
\end{figure}

\begin{figure}[H]
\includegraphics[width=1.\columnwidth,height=\columnwidth]{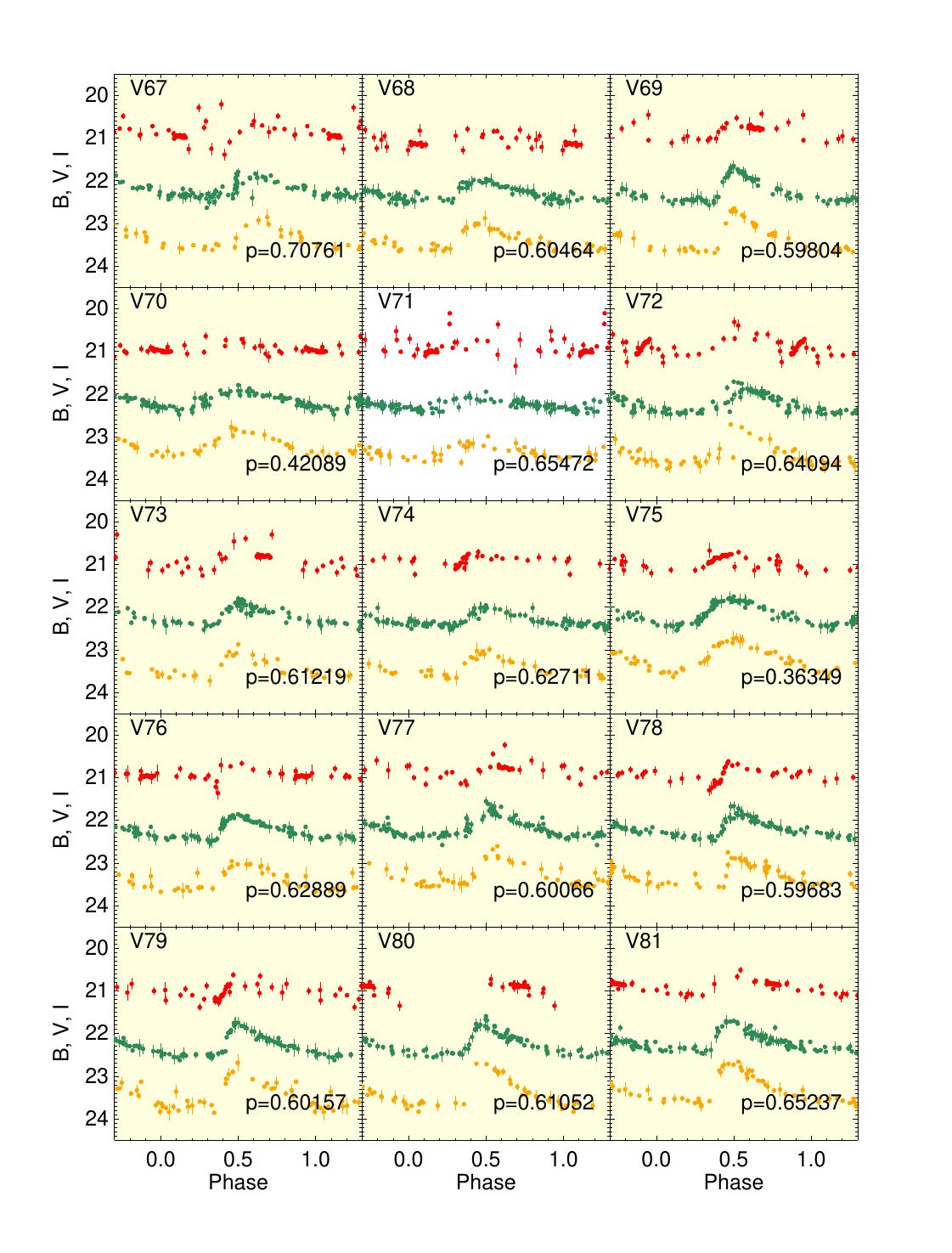}  
\caption{\ref{fig:RRL_LC_1} continued.}
\label{fig:RRL_LC_5} 
\end{figure}

\begin{figure}[H]
\includegraphics[width=1.\columnwidth,height=\columnwidth]{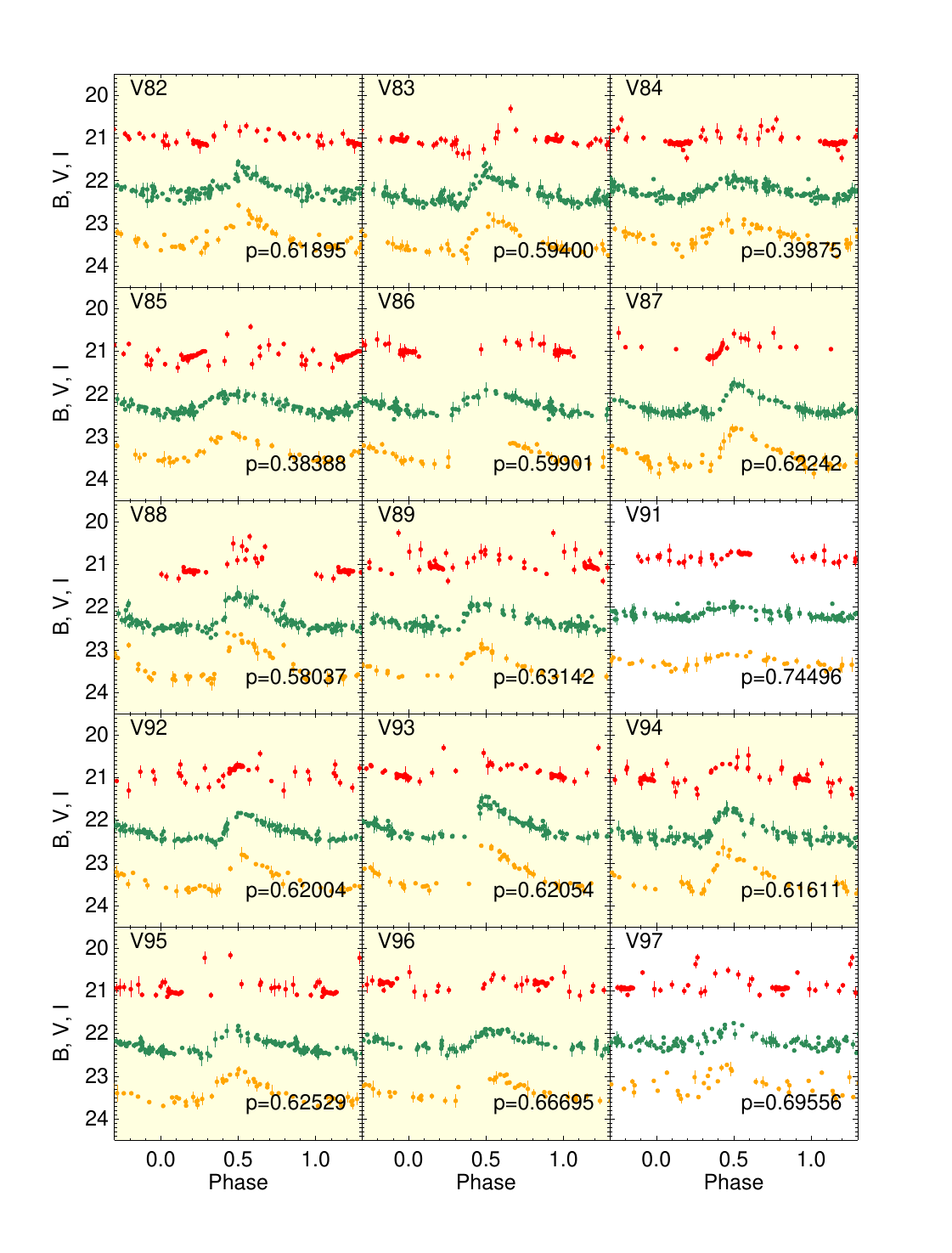}  
\caption{\ref{fig:RRL_LC_1} continued.}
\label{fig:RRL_LC_6} 
\end{figure}

\begin{figure}[H]
\includegraphics[width=1.\columnwidth,height=\columnwidth]{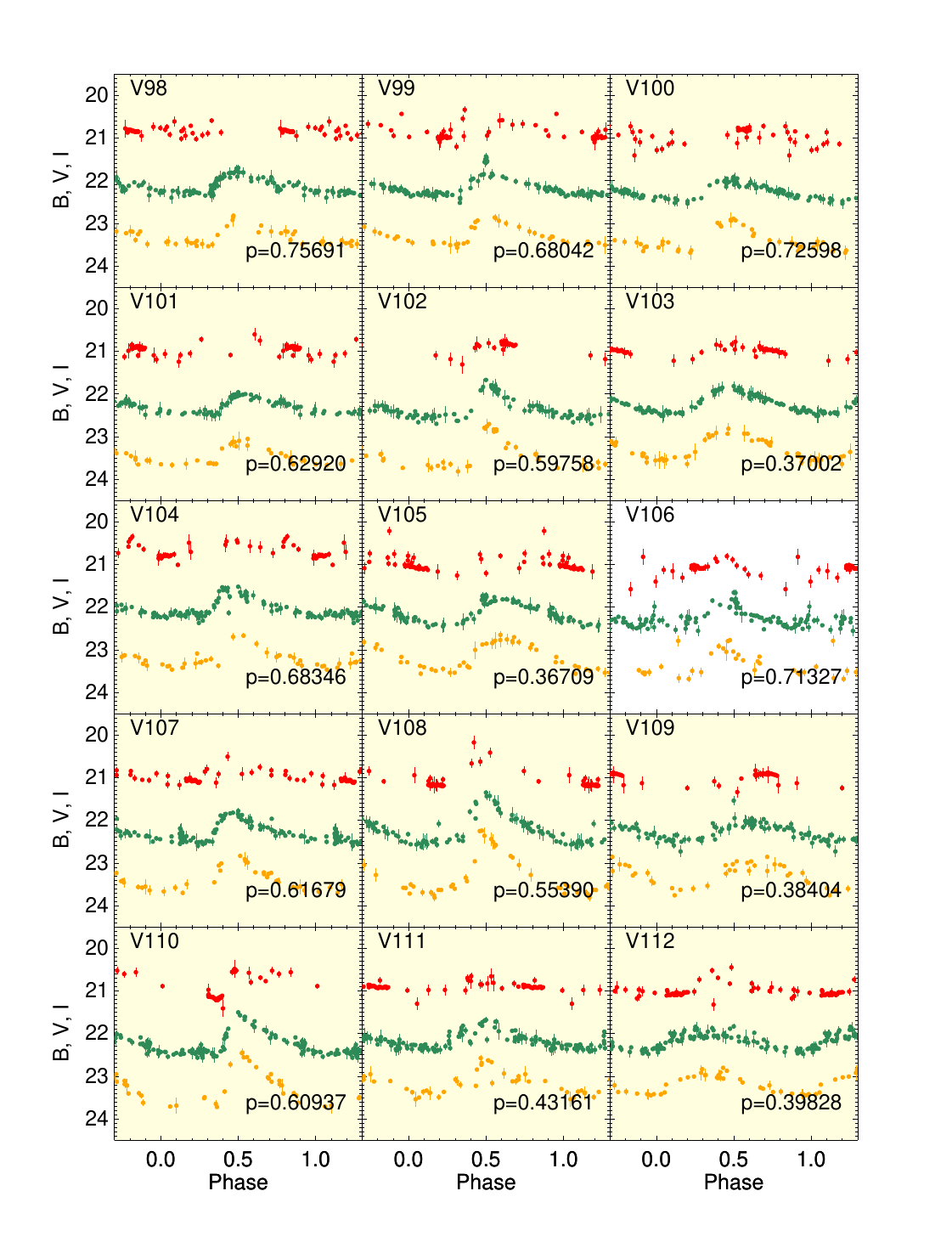}  
\caption{\ref{fig:RRL_LC_1} continued.}
\label{fig:RRL_LC_7} 
\end{figure}

\newpage

\section{Light curves: Anomalous Cepheid}\label{sec:lcv_ac}
\FloatBarrier
$BVI$-band light curves of the AC identified in CVnI

\begin{figure}[h]
\centering
\includegraphics[width=0.6\columnwidth]{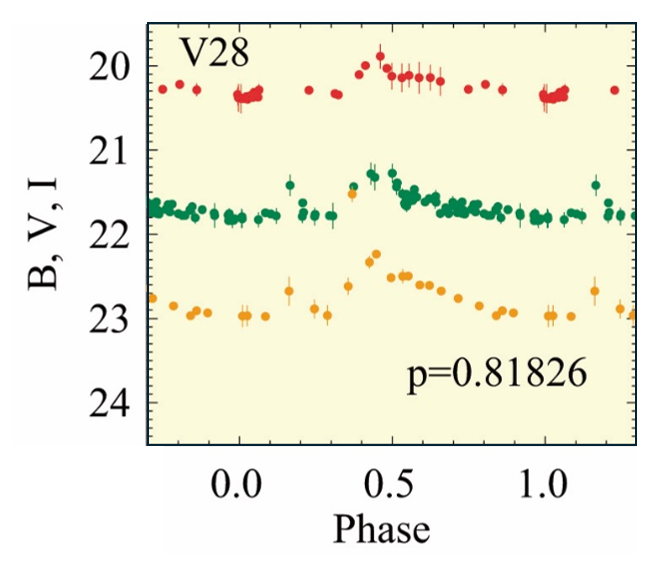}
\caption{\textit{B} (bottom), \textit{V} (centre), \textit{I} (top)-band light curves for AC stars in CVnI.}
\label{fig:AC_LC}
\end{figure}

\FloatBarrier

\section{Light curves: Peculiar variables}\label{sec:lcv_peculiar}
\FloatBarrier
$BVI$-band light curves of the Peculiar variables (evolved RRLs) identified in CVnI

\begin{figure}[h]
\centering
\includegraphics[width=0.8\columnwidth]
{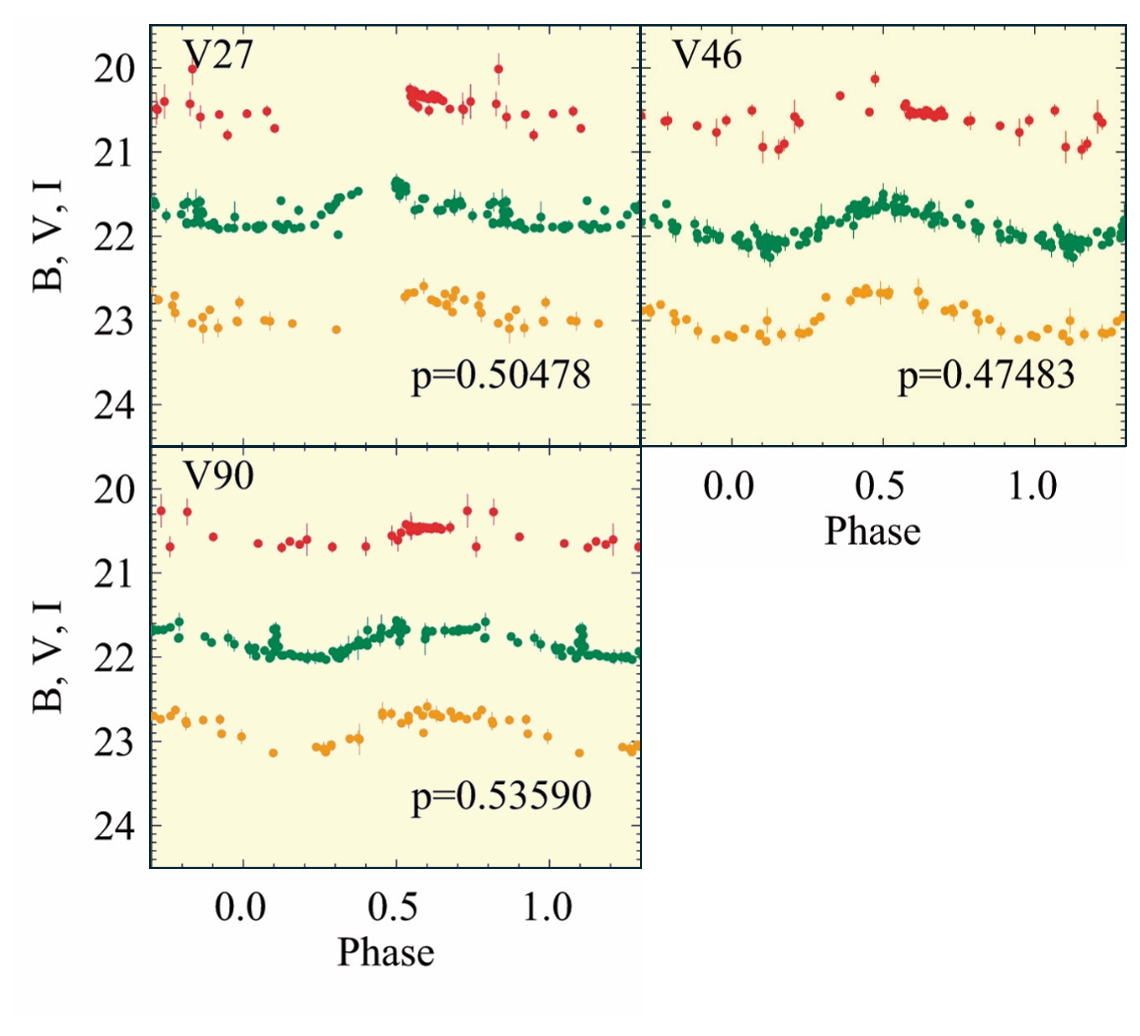}
\caption{\textit{B} (bottom), \textit{V} (centre), \textit{I} (top)-band light curves for AC stars in CVnI.}
\label{fig:peculiar}
\end{figure}

\FloatBarrier

\section{Light curves: Field stars}\label{sec:field}
\FloatBarrier
$BVI$-band light curves of the field classified V25 and V113 stars.

\begin{figure}[h]
\includegraphics[width=\columnwidth]{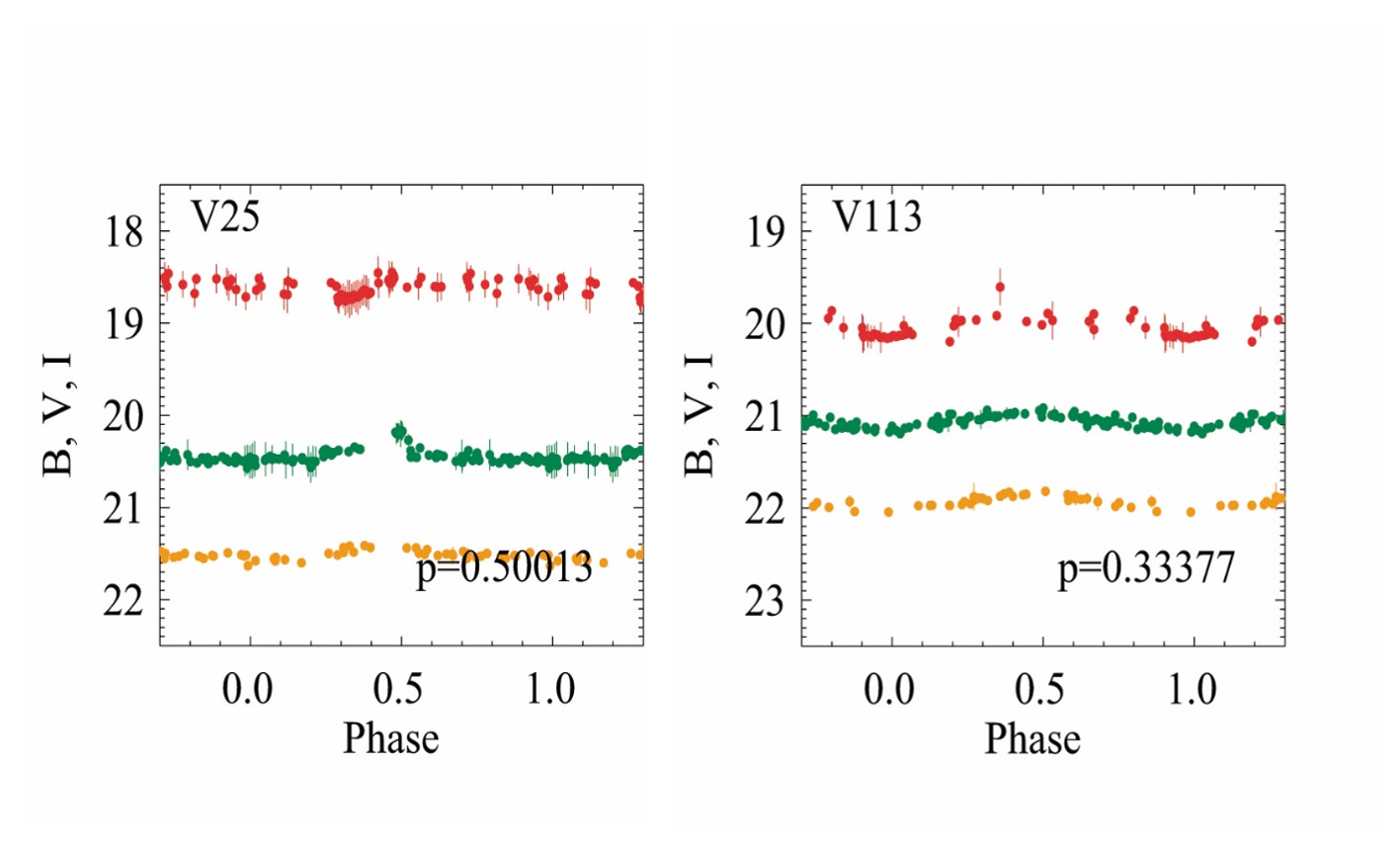}
\caption{\textit{B} (bottom), \textit{V} (centre), \textit{I} (top)-band light curves for field stars.}
\label{fig:field}
\end{figure}

\newpage

\section{Comparison with previously confirmed variable stars }\label{sec:Comp_previous}

\begin{figure}[h]
\includegraphics[width=1.05\columnwidth]{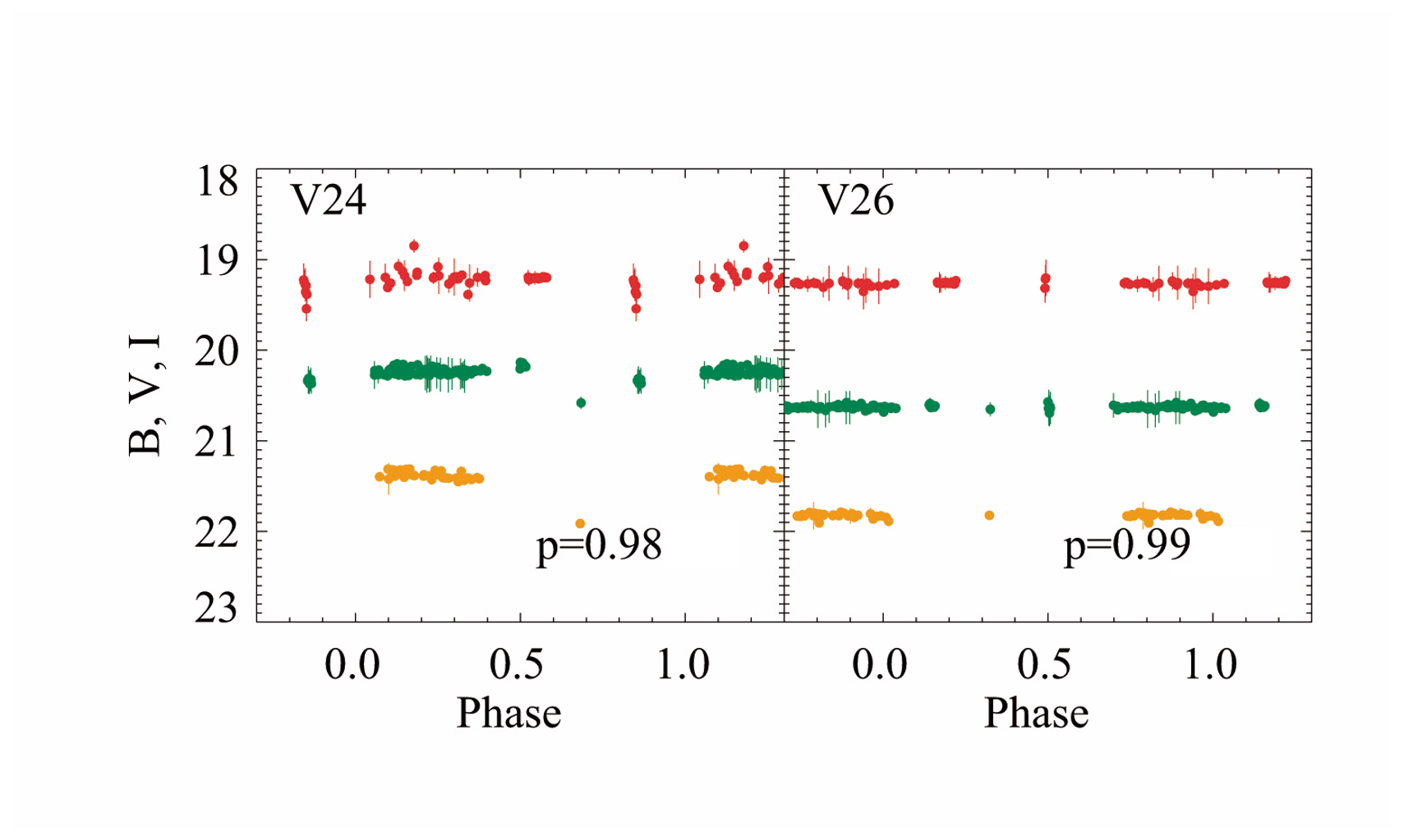}
\caption{light curves for discarded stars V24 and V26.}
\label{fig:V24_and_V26_lcvs}
\end{figure}

\FloatBarrier
\citet{2008ApJ...674L..81K} confirmed 26 variable stars in CVnI (V1 to V26). In this work, we observed and analysed all of them, finding very good agreement both in their classification and in their periods, except for three of them: V24, V25 and V26. They considered all three as ‘potential’ ACs, because their light curves had incomplete phase coverage. Our observations found that the light curves of V24 and V26 are not only incomplete, but show no signs of variability that would allow them to be identified as variable stars. We analysed their light curves using the periods indicated in \citet{2008ApJ...674L..81K}, confirming our results (see Figure \ref{fig:V24_and_V26_lcvs}). So we discarded them as variables. We confirm the variability of V25, but its position in the CMD and PL diagrams indicates that it is probably a field star, so we classified it as such.
 
\begin{figure}[h]
\centering
\includegraphics[width=0.6\columnwidth]{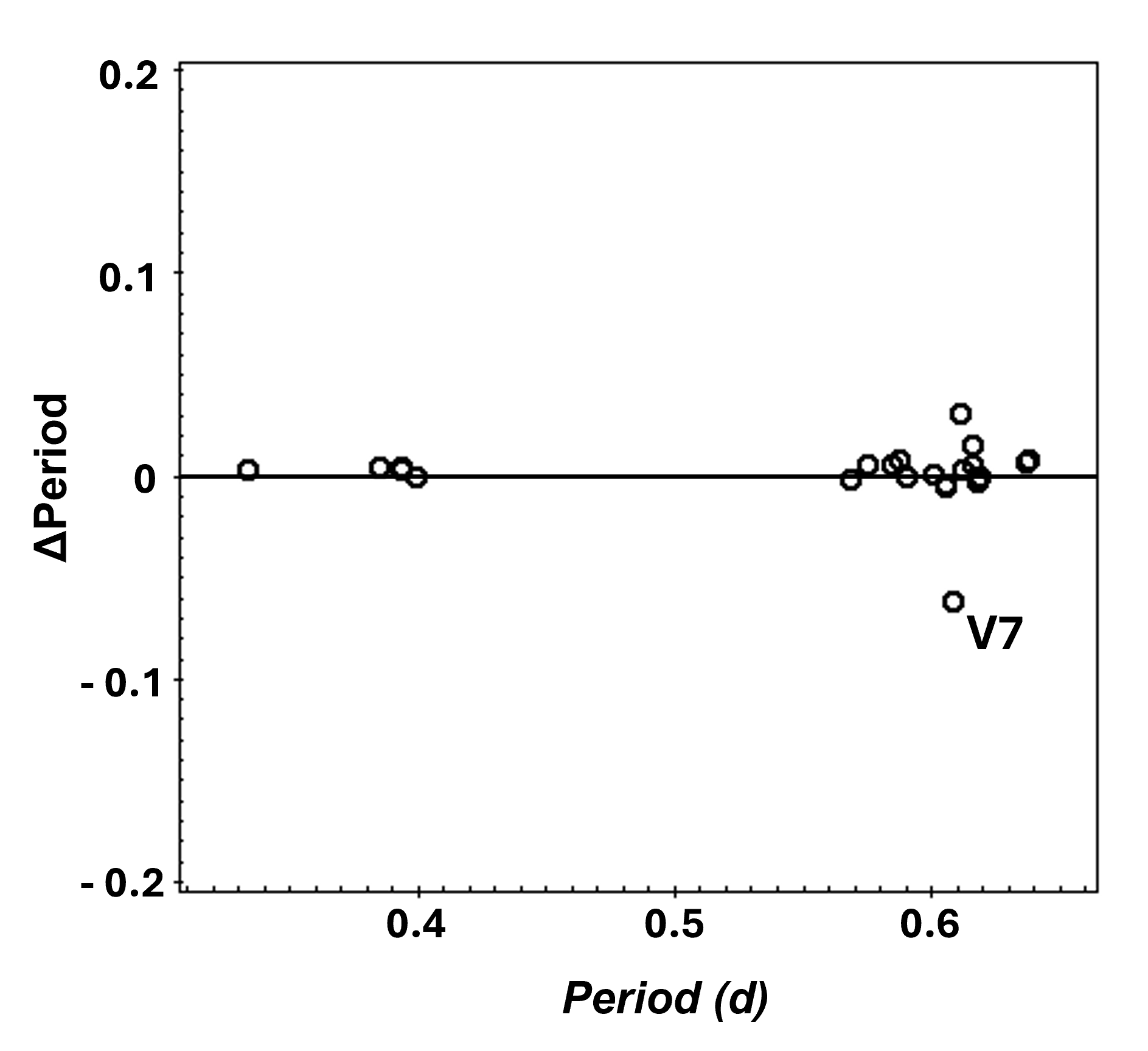}
\caption{$\Delta$Period between \citet{2008ApJ...674L..81K} confirmed RRLs and this work. V7 star presents the greater difference (see text for full explanation).}
\label{fig:Delta_periods}
\end{figure}

\begin{figure}[h]
\centering
\includegraphics[width=0.8\columnwidth]{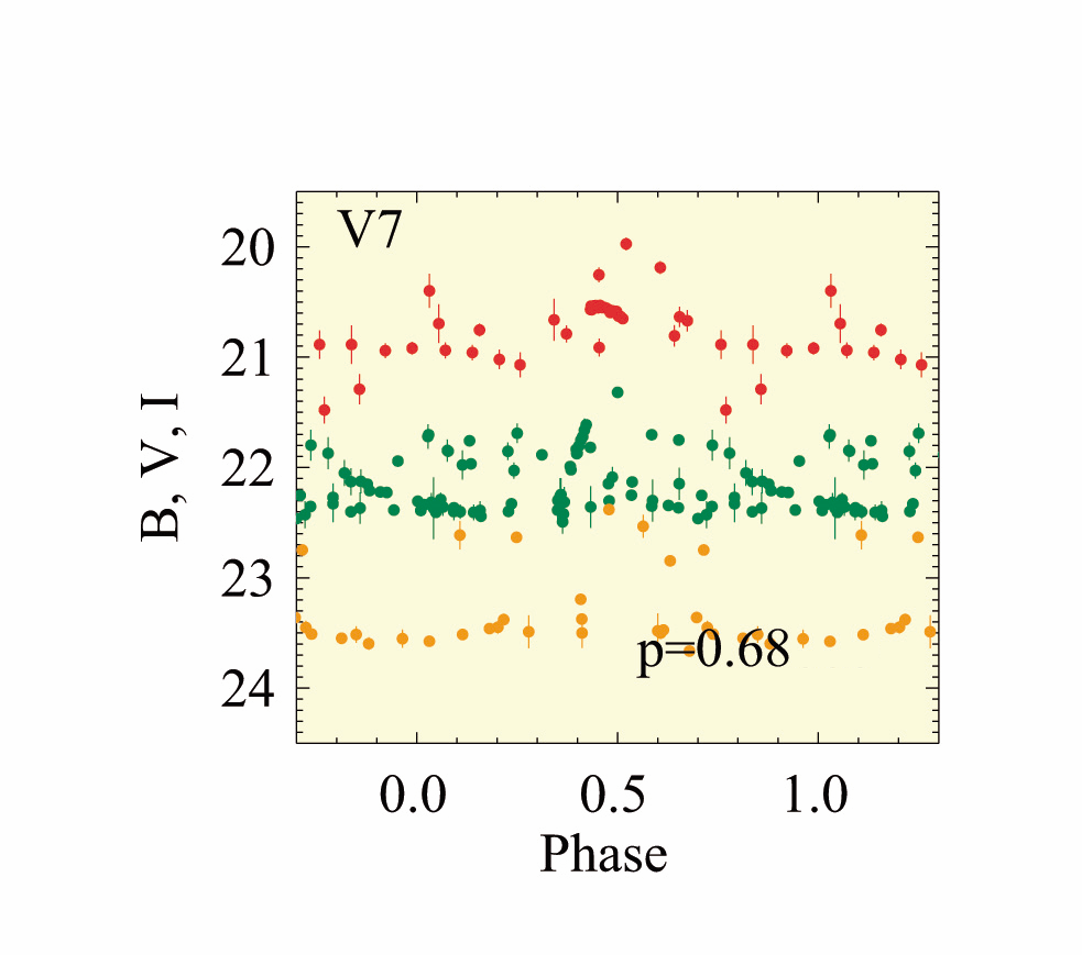}
\caption{light curve of V7 star with period obtained by \citet{2008ApJ...674L..81K}.}
\label{fig:V7_lcv_Kperiod}
\end{figure}

The comparison of periods for the rest 23 RRL stars is shown in Figure \ref{fig:Delta_periods}. The median of the differences is 0.003 days, with a standard deviation of 0.015 days, demonstrating the good agreement between the two studies, and only one star, V7, shows a significant difference in period, 0.06 days.  We analysed its light curve using the period found by \citet{2008ApJ...674L..81K}, finding that it is of much lower quality compared to that obtained with our period (see Figure \ref{fig:V7_lcv_Kperiod}). Thus, we therefore retained our period value as the more reliable one.

\end{appendix}

\end{document}